\documentclass[onecolumn, fleqn,usenatbib]{mnras}

\usepackage{newtxtext,newtxmath}
\usepackage{arydshln}
\usepackage[T1]{fontenc}

\def\apjl{ApJ}
\def\apjs{ApJS}
\def\ao{Appl.~Opt.}
\def\aap{A\&A}

\newcommand{\be}{\begin{equation}}
\newcommand{\ee}{\end{equation}}
\newcommand{\bary}{\begin{eqnarray}}
\newcommand{\eary}{\end{eqnarray}}

\DeclareRobustCommand{\VAN}[3]{#2}
\let\VANthebibliography\thebibliography
\def\thebibliography{\DeclareRobustCommand{\VAN}[3]{##3}\VANthebibliography}

\usepackage{epstopdf}
\usepackage{ulem}

\usepackage{amssymb}
\usepackage{times}
\usepackage{graphicx}
\usepackage{natbib}
\usepackage{textcase}
\usepackage{orcidlink}

\usepackage{lastpage}
\usepackage{multirow}
\usepackage{graphicx}

\usepackage[lofdepth,lotdepth]{subfig} 

\title[Accreting Magnetar Scenario in GRB 230307A]
{Prompt Emission and Soft X-ray Evolution of GRB 230307A in an Accreting Magnetar Scenario}

\author[Fraija, N.]{
Nissim Fraija\orcidlink{0000-0002-0173-6453}$^{1}$\thanks{E-mail: nifraija@astro.unam.mx} \\
$^{1}$Instituto de Astronom\' ia, Universidad Nacional Aut\'onoma de M\'exico, Circuito Exterior, C.U., A. Postal 70-264, 04510 M\'exico City, M\'exico\\
}

\date{Accepted XXX. Received YYY; in original form ZZZ}

\pubyear{\the\year{}}

\begin{document}
\label{firstpage}
\pagerange{\pageref{firstpage}--\pageref{LastPage}}
\maketitle

\begin{abstract}

GRB~230307A is an exceptionally bright long-duration
gamma-ray burst associated with a compact binary merger
and kilonova emission. Its gamma-ray light curve exhibits
two emission episodes separated by a pronounced dip,
whereas the soft X-ray emission evolves more smoothly.
We investigate a fallback-accreting millisecond magnetar
scenario by modelling the soft X-ray observations from
the Lobster Eye Imager for Astronomy (LEIA) and
interpreting the Fermi Gamma-ray Burst Monitor (GBM)
observations within a local synchrotron framework.
The soft X-ray modelling yields a surface magnetic field
$B=(0.65\pm0.28)\times10^{15}\,{\rm G}$, an initial spin
period $P=(1.11\pm0.39)\,{\rm ms}$, and a fallback
timescale $t_{\rm fb}=43.8\pm3.3\,{\rm s}$ under the adopted
stellar and outflow assumptions, with formal covariance uncertainties.
The inferred propeller--accretion transition is temporally
compatible with the observed dip within these uncertainties.  In the emitting region, the magnetic energy density
tracks the local dissipated energy density, while
a common electron residence time determines
the cooling break and electron population. Under synchrotron-dominated cooling, the observed spectral evolution implies that Episode~I moves
further into fast cooling, whereas Episode~II
approaches marginal fast cooling. For a weakly varying fraction of synchrotron emission within the GBM band, the local-emission interpretation
of Episode~II requires a faster decline in the efficiency
of energy transfer to non-thermal electrons than in Episode~I, accompanied by a decrease in the number of electrons within the emitting region. The GBM data thus constrain the electron injection and cooling histories in the two episodes; whether the engine transition drives their evolution remains open.

\end{abstract}




\section{Introduction}

Gamma-ray bursts (GRBs), extremely brief cosmic explosions, are traditionally classified as long or short based on their prompt emission duration \citep[$T_{90}$;][]{Kouveliotou1993}. Short-duration GRBs ($T_{90} \lesssim 2\,{\rm s}$) primarily result from the merger of compact objects, such as binary neutron star systems
\citep[BNS;][]{1992ApJ...392L...9D, 1992Natur.357..472U, 1994MNRAS.270..480T} or neutron star (NS) - black hole \citep[BH;][]{1992ApJ...395L..83N}. Long-duration GRBs ($T_{90} \gtrsim 2\,{\rm s}$) stem from a subset of massive star core-collapse (CC) events \citep{1993ApJ...405..273W, 1998Natur.395..670G, 1999Natur.401..453B, 2001ApJ...550..410M, 2003Natur.423..847H, 2006ARA&A..44..507W, 2012grbu.book..169H}.  A notable distinction is that short-duration GRBs are associated with kilonova emissions \citep[e.g., see][]{2013Natur.500..547T, 2017ApJ...848L..13A}, while long-duration GRBs are linked to supernova phenomena \citep[e.g., see][]{1998Natur.395..670G, 1999Natur.401..453B, 2003Natur.423..847H, 2006ARA&A..44..507W}.  The compact-object or CC remnant is theorized to be either a rapidly accreting BH \citep[e.g., see][]{2000ApJ...528L..29B, 2006PhRvD..73f4027S, 2011ApJ...732L...6R} or a long-lived millisecond magnetar—a fast-spinning, highly magnetized NS
\citep[e.g., see][]{1992ApJ...392L...9D, 1992Natur.357..472U, 1994MNRAS.270..480T, 2011MNRAS.413.2031M}.

Prompt gamma-ray emission originates mainly from internal shocks and/or magnetic reconnections, converting kinetic and/or magnetic energy into radiation, respectively. In highly magnetized relativistic outflows, magnetic reconnections dominate, while internal shocks prevail in less magnetized ones. The dissipation process determines whether magnetic energy accelerates baryons or converts to internal energy. Following the prompt phase, the afterglow spans from radio to gamma-rays. As the relativistic jet interacts with the circumburst medium, it forms forward \citep{1995ApJ...455L.143S, 1998ApJ...497L..17S, 1999ApJ...513..669K} and reverse shocks \citep{2000ApJ...545..807K, 2003ApJ...597..455K, 2016ApJ...818..190F}, transferring substantial energy. In both shocks, electrons are accelerated, producing synchrotron radiation \citep{1998ApJ...497L..17S,2009MNRAS.400L..75K, 2010MNRAS.409..226K,2013ApJ...763...71A} and synchrotron self-Compton (SSC) emission \citep{2019ApJ...883..162F,2021ApJ...918...12F, 2019arXiv191109862Z}.\\

At 15:44:06.67 UTC ($T_0$) on 7 March 2023, GRB 230307A triggered the Gamma-ray Burst Monitor (GBM) instrument on board the Fermi satellite \citep{2025ApJ...994...17D}.   GRB 230307A, an atypical burst, displayed a long duration of $T_{90}=34.56\pm 0.57\,{\rm s}$ and a fluence of $(6.020\pm 0.021)\times 10^{-3}\,{\rm erg\,cm^{-2}}$ in the $10$--$10^{4}\,{\rm keV}$ band, ranking it as the second brightest burst observed \citep{2025ApJ...994...17D}.  Multiple space missions, including GECAM \citep{2023GCN.33406....1X, 2025NSRev..12E.401S}, Konus/WIND \citep{2023GCN.33427....1S}, AGILE \citep{2023GCN.33412....1C}, Solar Orbiter STIX instrument \citep{2023GCN.33410....1X},  LEIA \citep{2025NSRev..12E.401S} and the X-ray Telescope (XRT) onboard Neil Gehrels Swift Observatory \citep{2023GCN.33419....1E}, also observed GRB 230307A.  Follow-up observations of H-alpha, N-II, and S-II emission lines suggested the burst's association with a nearby galaxy at a redshift of ${\rm z = 0.065}$ \citep{2023GCN.33485....1G}.

A fallback-accreting magnetar has recently been proposed to interpret the prompt and early X-ray evolution of GRB 211211A \citep{2026MNRAS.549ag949F}. Motivated by this result, we investigate whether the same physical framework can consistently account for the more complex temporal evolution observed in GRB 230307A.   This manuscript is arranged as follows.  In Section \ref{sec_2}, we present the Fermi-GBM, LEIA and XRT data.  In Section \ref{sec_3}, we model and interpret the gamma- and X-ray light curves in terms of the millisecond magnetar scenario.  In Section \ref{sec:4} we discuss the results and finally in Section \ref{sec_5} we provide a summary. We adopt a standard flat $\Lambda$CDM cosmological framework throughout this analysis, with Hubble constant $H_0 = 67.4\,{\rm km\,s^{-1}\,Mpc^{-1}}$, matter density parameter $\Omega_{\rm M} = 0.315$, and dark energy density parameter $\Omega_\Lambda = 1 - \Omega_{\rm M} = 0.685$ \citep{2020A&A...641A...6P}.   Observer-frame (comoving-frame) quantities are denoted by unprimed (primed) symbols.

\section{GRB 230307A: High-energy Observations}\label{sec_2}

\subsection{Fermi-GBM Data}\label{sec:gbmdata}
On 2023 March 07 at 15:44:06.67 UT, Fermi-GBM detected GRB 230307A, one of its brightest bursts to date. Ground analysis of the trigger data yielded a location of RA = 54.06 and DEC = -76.61 (J2000). The burst has a duration of $T_{90}=34.56\pm0.57\,{\rm s}$. \cite{2025ApJ...994...17D} report a total fluence of
$(6.020\pm0.021)\times10^{-3}\,{\rm erg\,cm^{-2}}$
in the $10$--$10^{4}\,{\rm keV}$ band and an
isotropic-equivalent gamma-ray energy of
$E_{\rm \gamma,iso}=(6.973\pm0.016)\times10^{52}\,{\rm erg}$,
calculated over $1$--$10^{4}\,{\rm keV}$ for $z=0.065$.

Previous studies have characterized the temporal evolution of GRB 230307A using Fermi-GBM data. \cite{2025ApJ...994...17D} examined five energy bands ($8-20$, $50-300$, $300-900$, $900-2000\,{\rm keV}$, and $5-10\,{\rm MeV}$), while \cite{2023ApJ...954L..29D} analyzed the $7-99\,{\rm keV}$ and $0.883-38.367\,{\rm MeV}$ ranges. \cite{2025ApJ...994...17D} identify the parabolic dip over $t_0+17.264$--$t_0+19.604\,{\rm s}$. Both works distinguish a precursor, a main emission episode, and extended emission. \cite{2025ApJ...994...17D} report a precursor from $-0.064$ to $0.355\,{\rm s}$ relative to the trigger and main emission from $0.355$ to $17.264\,{\rm s}$.  In their description of the light curve, they report significant late emission from $19.02$ to $95.770\,{\rm s}$. Hereafter, Episode~I denotes the main emission before the dip, excluding the precursor. We define the start of Episode~II at $19.604\,{\rm s}$ after the trigger, the end of the dip in their spectral analysis (their Table~1).

\cite{2023ApJ...954L..29D} and \cite{2025ApJ...994...17D} revealed that the initial triggering pulse was more prominent at lower energies, exhibiting characteristics typical of GRB precursors. The precursor's spectrum was best described by a Band model, with no significant evidence for a thermal component.  The main episode featured multiple pulses with higher variability compared to other phases, exhibiting a minimum variability timescale of $3.1 \pm 0.7\,\rm ms$ \citep{2025ApJ...994...17D}. Using the shifted observer time $\tau=t-7\,{\rm s}$, where $t$ is measured from the trigger, the temporal decay indices reported by \cite{2025ApJ...994...17D} imply \(F_{\rm GBM}\propto\tau^{-0.71\pm0.07}\), \(E_{\rm break}\propto\tau^{-1.30\pm0.11}\), and \(E_{\rm peak}\propto\tau^{-0.31\pm0.07}\) before the dip.\footnote{For the Episode~I peak-energy decay index, we use
$-0.31\pm0.07$, as quoted in Section~4.5 of the arXiv version
(arXiv:2507.12637v1) of \cite{2025ApJ...994...17D};
their Figure~9 instead shows an uncertainty of $\pm0.04$.
We use the larger quoted uncertainty throughout our error propagation.} After the dip, the corresponding evolutions are \(F_{\rm GBM}\propto\tau^{-2.81\pm0.24}\), \(E_{\rm break}\propto\tau^{-0.59\pm0.14}\), and \(E_{\rm peak}\propto\tau^{-1.19\pm0.16}\). Here, \(F_{\rm GBM}\) denotes the energy flux integrated over 10–1000 keV, and these scalings apply to the fitted decay intervals.

\subsection{LEIA Data}

The Lobster Eye Imager for Astronomy (LEIA), an Einstein Probe mission pathfinder, detected GRB 230307A coincident with the Gravitational wave high-energy Electromagnetic Counterpart All-sky Monitor (GECAM) trigger. LEIA observed the burst for $\sim$ 200 s in the 0.5-4 keV range, measuring a peak flux of $3.6^{+0.6}_{-0.5}\times 10^{-7}\,{\rm erg\,cm^{-2}\,s^{-1}}$ with a temporal break at $79.6^{^+5.5}_{-5.8}\,{\rm s}$ \citep{2025NSRev..12E.401S}.

\section{LEIA Light-Curve Modeling and Interpretation of the Fermi-GBM Emission}\label{sec_3}

\subsection{An accreting Magnetar scenario}\label{prompt}
\label{magnetar_scenario}

{ We consider a magnetar powered by fallback accretion to interpret the LEIA and Fermi-GBM observations of GRB 230307A. Following \cite{2026MNRAS.549ag949F},
the numerical model evolves the stellar spin under the combined action of accretion and electromagnetic torques. Below, we introduce the governing equations and discuss three analytical limits that clarify the relevant timescale assumptions. These limiting expressions provide physical insight into the model, whereas the numerical solution retains the time-dependent spin evolution.}

In compact binary mergers, a significant fraction of the ejecta remain marginally bound, circularizing to form a fallback disk around the remnant \citep[e.g., see][]{2007MNRAS.376L..48R, 2007NJPh....9...17L, 2013MNRAS.435..502F}. The disk's evolution is governed by viscous angular-momentum transport, leading to shallow accretion profiles $\propto t^{\frac12}$ and $\dot{M}\propto t^{-\frac53}$ at early and late times \citep{2011ApJ...736..108P, 2017MNRAS.470.4925G, 2018ApJ...857...95M, 2026MNRAS.549ag949F}.   The fallback supply rate used in the numerical calculation
is described by the smooth prescription
\begin{equation}
\dot M(t)=\frac{2M_{\rm fb}}{3t_{\rm fb}}
\left[
\left(\frac{t}{t_{\rm fb}}\right)^{-1/2}
+
\left(\frac{t}{t_{\rm fb}}\right)^{5/3}
\right]^{-1},
\label{M_dot_va}
\end{equation}
where $t_{\rm fb}$ is the characteristic transition
timescale and $M_{\rm fb}$ sets the mass normalization.
This prescription approaches
$\dot M\propto t^{1/2}$ for $t\ll t_{\rm fb}$
and $\dot M\propto t^{-5/3}$ for $t\gg t_{\rm fb}$.
The total supplied mass is
$M_{\rm supplied}\equiv\int_0^\infty\dot M(t)\,dt
=4\pi M_{\rm fb}/[13\sin(9\pi/13)]
\simeq1.175M_{\rm fb}$.   The stellar spin evolves according to
\begin{equation}
\label{eq:spin_evolution}
I\frac{d\Omega}{dt}=N_{\rm acc}-N_{\rm dip},
\end{equation}
where $N_{\rm acc}=\dot{M}(G\,M_{\rm ns}\,r_{\rm m})^\frac12\, \left[ 1-\left( \frac{r_{\rm m}}{r_{\rm c}} \right)^\frac32 \right]$ is the accretion torque and 

\be\label{N_dip}
N_{\rm dip} \simeq
\begin{cases}
\frac{\mu^2\Omega^3}{c^3} \frac{r^2_{\rm lc}}{r^2_{\rm m}}  \hspace{0.8cm} R_{\rm ns}<r_{\rm m}<r_{\rm lc}\,, \cr
\frac{\mu^2\Omega^3}{c^3}   \hspace{1.3cm} r_{\rm lc}\leq r_{\rm m}\,, \cr
\end{cases}
\ee
is the electromagnetic spin-down torque \citep{2018ApJ...857...95M}. The enhanced torque inside the light cylinder is motivated by simulations in which the disk opens stellar magnetic flux \citep{ParfreyTchekhovskoy2024,Prasanna2026}. The enhanced-torque branch inside the light cylinder applies on either side of corotation; the sign of the accretion torque distinguishes the propeller and accreting regimes.   The terms $r_{\rm m}$, $r_{\rm c}$ and $r_{\rm lc}$ correspond to the  Alfv\'en ({\small $\sim 22.29 \,{\rm km}\, M^{-\frac17}_{\rm 1.4}\,\dot{M}^{-\frac27}_{\rm -2}\,B^{\frac47}_{15}$}), corotation ({\small $\sim 16.76 \,{\rm km}\,  M^{\frac13}_{\rm 1.4} \,P^{\frac{2}{3}}_{-3}$}) and light cylinder radii ({\small$\sim 47.71\,{\rm km}\, P_{-3}$}), respectively, where $\mu=BR^3_{\rm ns}$ is the dipole magnetic moment, $B$ is the dipole magnetic field, $R_{\rm ns}$ is the NS radius, $c$ is the speed of light, $\Omega=2\pi/P$ is the angular frequency, $P$ is the spin period,  $M_{\rm ns}$ is the NS mass, and $G$ is the gravitational constant.  

We integrate Eq.~(\ref{eq:spin_evolution}) with the time-dependent fallback supply and use the enhanced-torque expression throughout, starting at $t_{\rm src}=0.01\,{\rm s}$ with $P=P_0$. For the fitted solution, $R_{\rm ns}<r_{\rm m}<r_{\rm lc}$
holds throughout the fitted data intervals; the very brief extrapolation
outside this ordering before those intervals is not used to interpret
observed emission. The electromagnetic luminosity is evaluated using the
instantaneous spin,
\begin{equation}
L_{\rm sd}=\Omega N_{\rm dip}.
\end{equation}
For a constant moment of inertia, this quantity should be
distinguished from the net rate of rotational-energy loss,
$-\dot{E}_{\rm rot}=\Omega(N_{\rm dip}-N_{\rm acc})$.
The analytical expressions below describe limiting regimes
and do not replace the numerical integration. We distinguish
three cases of interest.

\subparagraph{Case I: The isolated spin-down limit.}
In the absence of an accretion torque and of disk-induced
modifications to the electromagnetic torque, the spin
evolution reduces to
\begin{equation}
\label{case_1}
\frac{d\Omega}{dt}
+\frac{\mu^2}{Ic^3}\Omega^3=0.
\end{equation}
For constant $I$ and $\mu$, its solution is
\begin{equation}
\Omega(t)=\Omega_0
\left(1+\frac{t}{t_{\rm sd}}\right)^{-1/2},
\qquad
t_{\rm sd}=\frac{Ic^3}{2\mu^2\Omega_0^2}.
\end{equation}
The corresponding electromagnetic luminosity is \citep{2001ApJ...552L..35Z}
\begin{equation}
L_{\rm sd}(t)=\frac{\mu^2\Omega_0^4}{c^3}
\left(1+\frac{t}{t_{\rm sd}}\right)^{-2}\,.
\end{equation}
Thus, the approximation $\Omega\simeq\Omega_0$ applies for $t\ll t_{\rm sd}$. The condition $N_{\rm acc}=0$ alone does not imply this isolated limit, since a surrounding disk can still modify the electromagnetic torque.

\subparagraph{Case II: Early fallback with a small change
in spin.}
For the smooth fallback prescription adopted in the
numerical model, the early-time limit $t\ll t_{\rm fb}$
gives $\dot{M}\propto t^{1/2}$. Consequently, at fixed
stellar mass, radius, and magnetic field,
$r_{\rm m}\propto\dot{M}^{-2/7}\propto t^{-1/7}$.
In the propeller regime
$r_{\rm c}<r_{\rm m}<r_{\rm lc}$, the electromagnetic
luminosity therefore satisfies
\begin{equation}
\label{Lsd}
L_{\rm sd}(t)
\simeq \frac{\mu^2}{c\,r_{\rm m}^2(t)}\Omega^2(t)
\propto t^{2/7}\Omega^2(t).
\end{equation}
The $t^{2/7}$ scaling in Eq.~(\ref{Lsd}) additionally
assumes $\Omega(t)\simeq\Omega_0$. Its domain of validity
is therefore restricted to
\begin{equation}
t\ll t_{\rm fb},
\qquad
t<t_{\rm eq},
\qquad
\frac{|\Omega(t)-\Omega_0|}{\Omega_0}\ll1,
\end{equation}
while the system remains in the stated propeller regime.
Here, $t_{\rm eq}$ denotes the characteristic time for
approaching the equilibrium regime. The relevant local
spin-evolution timescale is
\begin{equation}
t_{\rm spin}(t)
\equiv\frac{\Omega}{|\dot{\Omega}|}
=\frac{I\Omega}{|N_{\rm dip}-N_{\rm acc}|}.
\end{equation}
Unlike the isolated-pulsar $t_{\rm sd}$, this timescale
includes both torques and generally evolves with time.
The constant-spin approximation requires a small
accumulated spin change over the interval considered;
it is not assumed to remain valid throughout the
observations.

The scaling $L_{\rm sd}\propto t^{2/7}$ corresponds to
the rising fallback branch, for which
$\dot{M}\propto t^{1/2}$ at $t\ll t_{\rm fb}$.
More generally, within the regime
$r_{\rm c}<r_{\rm m}<r_{\rm lc}$, the electromagnetic
luminosity satisfies
\begin{equation}
L_{\rm sd}\propto \dot{M}^{4/7}\Omega^2(t)
\propto
\begin{cases}
t^{2/7}\Omega^2(t), & t\ll t_{\rm fb},\\
t^{-20/21}\Omega^2(t), & t\gg t_{\rm fb}.
\end{cases}
\end{equation}
Thus, if the accumulated fractional spin change remains
small, the corresponding temporal scalings are
$L_{\rm sd}\propto t^{2/7}$ and
$L_{\rm sd}\propto t^{-20/21}$, respectively.
The latter applies only if the system remains in the
same radius ordering and has not yet approached
equilibrium. It differs from the equilibrium-tracking
scaling $L_{\rm sd}\propto t^{-50/21}$ discussed below,
which includes the evolution of the stellar spin.

\subparagraph{Case III: Approximate equilibrium tracking
and late fallback.}
If the spin can track a state close to corotation,
$\Omega\simeq\Omega_{\rm K}(r_{\rm m})
=(GM_{\rm ns}/r_{\rm m}^3)^{1/2}$, while the magnetosphere
remains inside the light cylinder, the electromagnetic
luminosity scales as
\begin{equation}
L_{\rm sd}
\simeq\frac{\mu^2GM_{\rm ns}}{c\,r_{\rm m}^5}
\propto
\mu^{-6/7}M_{\rm ns}^{12/7}\dot{M}^{10/7}.
\end{equation}
For the adopted fallback prescription, the corresponding
asymptotic luminosity can be written as \citep{2026MNRAS.549ag949F}
\begin{equation}
\label{L_late}
L_{\rm sd,eq}\simeq
L_{\rm sd,eq,0}
\begin{cases}
\left(t/t_{\rm fb}\right)^{5/7},
& t_{\rm eq}\lesssim t\ll t_{\rm fb},\\[3pt]
\left(t/t_{\rm fb}\right)^{-50/21},
& t\gg t_{\rm fb},
\end{cases}
\end{equation}
where, using the adopted stellar radius and normalization, $L_{\rm sd,eq,0}\simeq 3.36\times10^{50}\,{\rm erg\,s^{-1}}\, B_{15}^{-6/7}M_{1.4}^{12/7} \dot{M}_{0,-2}^{10/7}$, where $\dot{M}_0=2M_{\rm fb}/(3t_{\rm fb})$ and $\dot{M}_{0,-2}=\dot{M}_0/(10^{-2}\,M_\odot\,{\rm s}^{-1})$. Both branches require approximate equilibrium tracking. The first exists only if this regime is reached sufficiently before the fallback turnover. These are asymptotic
expressions and do not describe the smooth transition at $t\sim t_{\rm fb}$.

Strictly, corotation and torque equilibrium are distinct:
$r_{\rm m}=r_{\rm c}$ makes $N_{\rm acc}=0$ in the adopted
prescription, whereas a stationary spin requires
$N_{\rm acc}=N_{\rm dip}$. The above scaling therefore
describes approximate tracking close to corotation,
rather than an exact zero-torque state at
$r_{\rm m}=r_{\rm c}$.

No universal ordering among $t_{\rm sd}$, $t_{\rm fb}$,
and $t_{\rm eq}$ is imposed on the numerical solution.
When the characteristic timescales are comparable,
the asymptotic expressions need not describe an extended
interval, and the full numerical spin evolution must
be retained. The characteristic period associated with corotation,
$r_{\rm m}=r_{\rm c}$, is
$P_{\rm eq}\simeq1.5\times10^{-3}\,{\rm s}\,
B_{15}^{6/7}M_{1.4}^{-5/7}\dot{M}_{-2}^{-3/7}$.
For the adopted stellar radius and moment of inertia,
the characteristic spin-adjustment timescale near
corotation is $t_{\rm adj}\equiv I/(\dot{M}r_{\rm m}^{2})
\simeq13.2\,{\rm s}\, B_{15}^{-8/7}M_{1.4}^{2/7}\dot{M}_{-2}^{-3/7}$.
This provides an estimate of the response timescale associated with the disk torque; the onset of approximate corotation tracking is determined
from the full numerical spin evolution.  We emphasize that the temporal evolution of the spin-down luminosity is dictated by the hierarchy of the fallback timescale ($t_{\rm fb}$) and the equilibrium timescale ($t_{\rm eq}$). Depending on this ordering, the luminosity will follow the regimes outlined in each case.  When the fallback and equilibrium timescales are near each other, the slope of spin-down luminosity could be estimated as $L_{\rm sd}(t)\propto t^{\rm m}$ where ${\rm m=\frac{log[L_{\rm sd}(t_2)/L_{\rm sd}(t_1)]}{log[t_2/t_1]}}$.

The relationship between magnetar spin-down luminosity and the observed isotropic X-ray flux involves two critical parameters: the radiation conversion efficiency ($\eta_{\rm x}$), which quantifies the fraction of rotational energy converted to X-ray photons, and the magnetar wind beaming factor $f_b$ ($f_b = 1-\cos\theta_j$), where $\theta_j$ represents the jet's half-opening angle that determines the solid angle subtended by the outflow. Therefore, the X-ray flux can be written as  
\be\label{Lx}
F_{\rm x}\simeq \frac{(1+z)^{1-\beta_{\rm x}}\eta_{\rm x}\,f_b^{-1}\,L_{\rm sd}}{4\pi d^2_{\rm z}},
\ee
with $d_{\rm z}$ the luminosity distance \citep{1972gcpa.book.....W}  and $\beta_{\rm x}$ lies in the range of $\sim 0.8 - 1$.

\subsubsection{The magnetization parameter}

In the Poynting-flux-dominated regime, gamma-ray emission arises from magnetic reconnections, potentially triggering internal shell collisions.  The Internal-Collision-induced MAgnetic Reconnection and Turbulence (ICMART) model requires moderate magnetization \citep[$1 \lesssim \sigma \lesssim 100$;][]{2011ApJ...726...90Z}, while magnetic dissipation models can require $100 \lesssim \sigma \lesssim 3000$ for efficient prompt emission \citep{2018ApJ...857...95M}. This range is motivated in part by estimates of the bulk Lorentz factor \citep{2010ApJ...725.2209L, 2012MNRAS.420..483G}, with the relation $\sigma\sim\Gamma$ depending on the outflow acceleration and dissipation model.  The magnetization parameter can be estimated as
\be\label{sigma}
\sigma=\frac{L_j}{\dot{M}_j\,c^2}\,,
\ee
where $L_j=L_{\rm sd}$ represents the spin-down luminosity \citep{2009MNRAS.396.2038B} and $\dot{M}_j$ is the rate at which the baryon loading is ejected from the NS surface.

{
The neutrino-driven contribution to the baryon loading
of the stellar outflow is evaluated using the prescription
\begin{equation}
\label{Mdot_jet}
\dot{M}_j \simeq
\frac{R_{\rm ns}}{2r_{\rm m}}
\left[\dot{M}_{\nu,\rm ob}
+\dot{M}_{\nu,\rm acc}(\dot{M})\right]
\exp\left[\left(\frac{P_c}{P}\right)^{3/2}\right].
\end{equation}
Here, $\dot{M}_{\nu,\rm ob}$ denotes the mass-loss rate
driven by neutrino emission from the cooling newborn
NS, whereas $\dot{M}_{\nu,\rm acc}$ denotes
the additional wind mass loss associated with
accretion-powered neutrino emission. These quantities
are wind mass-loss rates, rather than accretion rates.
The exponential factor accounts for centrifugal enhancement,
with $P_c=2.7\,{\rm ms}\,(R_{\rm ns}/r_{\rm m})^{1/2}$
in the reference numerical prescription.
The geometric factor $R_{\rm ns}/(2r_{\rm m})$ describes
the fraction of the stellar surface threaded by open
magnetic field lines for $R_{\rm ns}<r_{\rm m}<r_{\rm lc}$
\citep{2018ApJ...857...95M}. The calculation uses this
factor without implementing a switch to
$R_{\rm ns}/(2r_{\rm lc})$ at $r_{\rm m}\geq r_{\rm lc}$;
its physical interpretation is therefore restricted
to the stated radius ordering. Over the interval in which we interpret the wind
magnetization, the calculated magnetospheric radius
satisfies $R_{\rm ns}<r_{\rm m}<r_{\rm lc}$, as shown
by the radius evolution in the bottom-left panel of
Figure~\ref{fig1:fit}. Thus, the adopted open-field
geometry is applied within its domain of validity.

We evaluate $\dot M_{\nu,\rm acc}$ using the fallback supply rate, which can exceed the rate at which matter reaches the stellar surface. In the nominal solution, the ratio $\dot M_{\nu,\rm acc}/\dot M_{\nu,\rm ob}$ is 0.045 at 5~s and 0.46 at 10~s, reaches unity at 12.25~s, and is 1.66 at the first corotation crossing (13.9~s; all observer times). Thus, the cooling NS dominates the early wind, but the accretion-powered term supplies about 62 per cent of the nominal wind loading by the end of the initial propeller phase. Propeller suppression cannot be neglected throughout this phase; we quantify its effect on the first $\sigma=100$ crossing in Section~\ref{sec:4}.

Disk winds can also reduce the mass reaching the surface, even after corotation. Radiation-MHD simulations show disk outflows from accreting neutron stars at much lower accretion rates \citep{R2Inoue2023,R2Kayanikhoo2025}; their mass-loss fractions cannot be transferred directly to this merger. In models of neutrino-cooled merger disks, neutrino irradiation can itself drive a wind \citep{R2Metzger2008}. Either loss of supply would reduce the accretion-powered stellar wind at fixed engine evolution. Our estimate does not include direct entrainment of disk ejecta into the jet.

To assess the sensitivity to the centrifugal geometry, we also
consider an effective-angle prescription motivated by
\cite{2022MNRAS.514.6011B},
\begin{equation}
\label{Pc_geometry}
P_c=2.1\,{\rm ms}
\left(\frac{R_{\rm ns}}{10\,{\rm km}}\right)^{3/2}
\left(\frac{M_{\rm ns}}{1.4M_\odot}\right)^{-1/2}
\sin\alpha.
\end{equation}
For the adopted stellar parameters, this gives
$P_c\simeq2.76\,{\rm ms}\,\sin\alpha$.
In that prescription, $\alpha=\max(\theta_{\rm open}/2,\chi)$,
where $\theta_{\rm open}$ is the polar-cap opening angle and
$\chi$ is the angle between the magnetic and rotation axes.
Equation~(\ref{Pc_geometry}) replaces the reference expression
for $P_c$; no additional factor $(R_{\rm ns}/r_{\rm m})^{1/2}$
is applied. We retain the exponential enhancement in
Eq.~(\ref{Mdot_jet}), corresponding to the maximum-enhancement
approximation, and hold the fitted engine evolution, open-surface
factor, and neutrino-driven mass-loss prescriptions fixed.
This is a sensitivity calculation for the centrifugal loading,
not a self-consistent oblique-rotator fit: any associated changes
to the open magnetic flux and spin-down torque are not included.}

\subsection{Modelling the soft X-ray observations}\label{sec_3.2}

We fit the LEIA soft X-ray light curve by non-linear least squares
in Python using \texttt{scipy.optimize.least\_squares}.
The observation times were converted to the source frame using
$t_{\rm src}=t_{\rm obs}/(1+z)$, with $z=0.065$; these source-frame times are used directly
in the integration.
The fitted fallback timescale $t_{\rm fb}$ is therefore a
source-frame quantity. We fix $M_{\rm fb}=0.8\,M_\odot$,
corresponding to a total supplied mass of approximately
$0.94\,M_\odot$ for the adopted prescription integrated over
$0<t<\infty$. We adopt a jet half-opening angle of
$\theta_j=10^\circ$, using the fiducial angular scale assumed by
\cite{2025ApJ...994...17D} in their high-latitude emission analysis.
The corresponding beaming factor is
$f_b=1-\cos\theta_j\simeq1.52\times10^{-2}$.
We fix the stellar mass, radius, and moment of inertia to
$M_{\rm ns}=1.4\,M_\odot$, $R_{\rm ns}=12\,{\rm km}$,
and $I=1.3\times10^{45}\,{\rm g\,cm^2}$, respectively.

We use 22 LEIA measurements whose bin centres span
$t_{\rm src}=2.99$--$159.74\,{\rm s}$ and whose bin boundaries
cover $0.50$--$186.05\,{\rm s}$. One additional point at
$t_{\rm src}=214.75\,{\rm s}$ is excluded because its tabulated
upper flux bound is smaller than its central value.
For each included bin, we compare the measured flux with the
model averaged over its temporal boundaries, assuming uniform
weight within the bin. We minimize
$\chi^2=\sum_i[(\overline F_{{\rm mod},i}-F_i)/\sigma_i]^2$,
using the upper quoted flux error when the model exceeds the
measurement and the lower error otherwise. The quoted flux
bounds are treated as $1\sigma$ uncertainties. Time-bin widths
enter the model average rather than an additional error term.
The fit varies $B$, $P_0$, $t_{\rm fb}$, and the flux normalization
in logarithmic coordinates, with multiple initial guesses.
We retain a local minimum satisfying the adopted radius ordering
over the fitted data intervals.

For the flux normalization, we retain the input conversion
$F_i=C_{\rm in}\mathcal L_i$, where $\mathcal L_i$ is the
tabulated ordinate in ${\rm erg\,s^{-1}}$ and
$C_{\rm in}=0.075/d_{\rm ref}^2$, with
$d_{\rm ref}=9.0719\times10^{26}\,{\rm cm}$.
The coefficient $0.075$ and $d_{\rm ref}$ are the numerical
constants used in the original input conversion.
Here, $d_{\rm ref}$ is a reference normalization distance,
distinct from the luminosity distance
$d_{\rm z}\simeq9.3535\times10^{26}\,{\rm cm}$ obtained from
the cosmology stated above at $z=0.065$.
To preserve the numerical fit convention, the efficiencies
reported here and in Table~\ref{tab:fits} are evaluated using
Eq.~(\ref{Lx}) with $d_{\rm z}$ replaced by $d_{\rm ref}$.
For fixed input fluxes and engine parameters, adopting the
cosmological distance instead would multiply these efficiencies
by $(d_{\rm z}/d_{\rm ref})^2$.
We set $\beta_{\rm x}=1$ when converting the fitted normalization
to $\eta_{\rm x}$; for a different spectral index, the constrained
combination at fixed reference distance and beaming factor is
$\eta_{\rm x}(1+z)^{1-\beta_{\rm x}}$.

The fit gives $\chi^2=28.29$ for 18 degrees of freedom
($\chi^2_\nu=1.57$). For the adopted fixed geometry, the inferred
X-ray efficiency is $\eta_{\rm x}=(1.62\pm0.76)\times10^{-4}$.
Table~\ref{tab:fits} lists the fitted
parameters and their formal $1\sigma$ uncertainties from the
local covariance matrix, transformed from logarithmic coordinates
without rescaling by $\chi^2_\nu$. These uncertainties describe
the local solution, include parameter correlations when propagated
to derived quantities, and do not include uncertainties in the
fixed stellar properties, jet opening angle, flux conversion, or torque prescription.

{ The mass scale of $1.4\,M_\odot$ used in the normalized
expressions is a fiducial reference and should not be
interpreted as a measurement of the merger-remnant mass.
At fixed magnetic field, stellar radius, accretion rate,
and instantaneous spin period, the adopted prescriptions
give $r_{\rm m}\propto M_{\rm ns}^{-1/7}$ and
$r_{\rm c}\propto M_{\rm ns}^{1/3}$, implying
$r_{\rm m}/r_{\rm c}\propto M_{\rm ns}^{-10/21}$.
A larger remnant mass can therefore modify the conditions
for the propeller--accretion transition. The mass also
affects the torque normalization and spin evolution through
the stellar moment of inertia, while the stellar radius
and stability depend on the equation of state.
Consequently, the inferred model parameters and transition
times are conditional on the adopted stellar properties;
quantifying their changes for a more massive remnant would
require a consistent recalculation and refitting.}

\begin{figure}
{ \centering
\resizebox*{0.75\textwidth}{0.55\textheight}
{\includegraphics{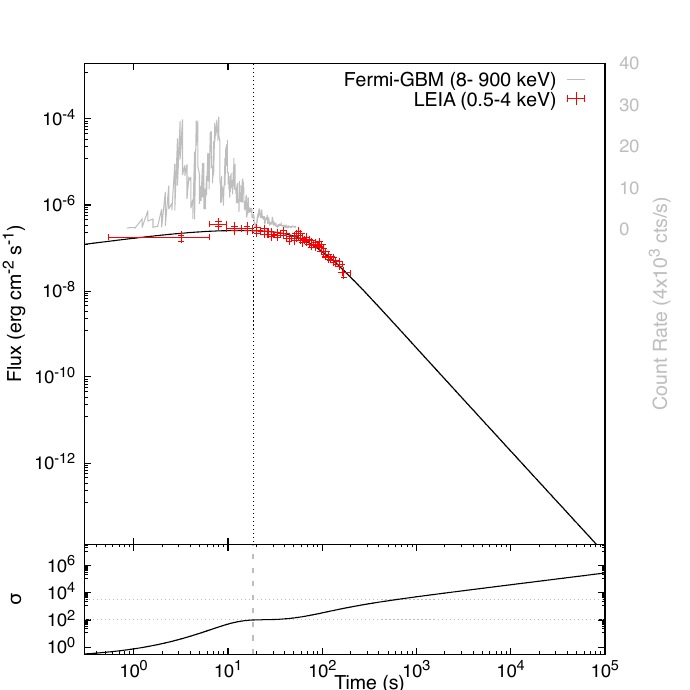}}\\
\resizebox*{0.45\textwidth}{0.35\textheight}
{\includegraphics{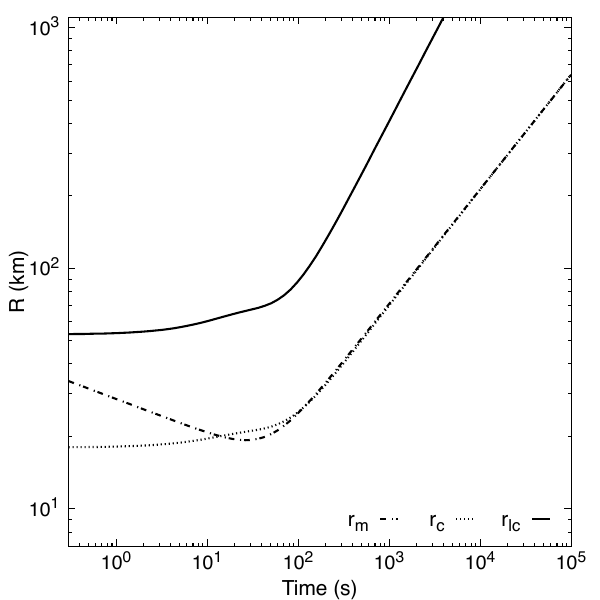}}
\resizebox*{0.45\textwidth}{0.35\textheight}
{\includegraphics{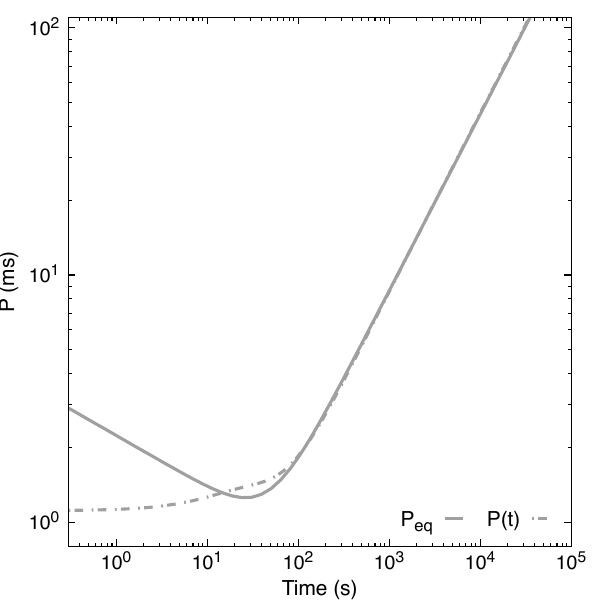}}
}
\caption{Top panel: Fermi-GBM and LEIA observations of
GRB~230307A, together with the best-fit electromagnetic
spin-down model for the LEIA emission. The sub-panel shows
the wind magnetization for the effective-angle sensitivity
case with $\alpha=35.86^\circ$, keeping the fitted engine
solution fixed. Horizontal lines delimit the magnetization
range considered here
($10^2\lesssim\sigma\lesssim3\times10^3$), and the vertical
line marks the crossing of $\sigma=100$ at approximately
$18.4\,{\rm s}$. The angle is selected to place this crossing
within the observed dip, as discussed in Section~\ref{sec:4}.
All plotted times are in the observer frame.
Bottom panels: Evolution of the characteristic radii
(left) and spin period (right). The engine parameters
are those listed in Table~\ref{tab:fits}.}
 \label{fig1:fit}
\end{figure}

The top panel of Figure~\ref{fig1:fit} compares the LEIA light
curve with the fitted spin-down luminosity. The numerical
luminosity has a broad maximum at approximately
$13\,{\rm s}$ in the observer frame, followed by a gradual
and subsequently steeper decline. It does not contain a sharp
luminosity discontinuity at the dip.
The bottom panels show the characteristic radii and spin period.
Initially, $r_{\rm m}>r_{\rm c}$, placing the system in the
propeller regime. The first crossing $r_{\rm m}=r_{\rm c}$
occurs at $t_{\rm src}\simeq13.06\,{\rm s}$, corresponding to
$t_{\rm cr,obs}=13.9\pm3.6\,{\rm s}$.
The quoted uncertainty is a formal $1\sigma$ estimate obtained
by linear propagation of the full fit covariance matrix.
The dip interval identified by \cite{2025ApJ...994...17D},
$17.264$--$19.604\,{\rm s}$ after the trigger, overlaps the upper
end of this approximate $1\sigma$ interval and lies within the
corresponding $2\sigma$ interval. We therefore regard the
transition and dip as temporally compatible at this formal
level, rather than as an exact coincidence.

At the first corotation crossing, $r_{\rm m}=r_{\rm c}$,
the accretion torque vanishes and subsequently becomes
positive as $r_{\rm m}<r_{\rm c}$. This permits accretion
in the adopted prescription but does not establish
stationary spin equilibrium, which requires
$N_{\rm acc}=N_{\rm dip}$.
The nominal solution has a second corotation crossing
at $t_{\rm src}\simeq109.5\,{\rm s}$
($t_{\rm obs}\simeq116.6\,{\rm s}$), after which the
accretion torque becomes negative again.
Thus, the equality $P(t)=P_{\rm eq}(t)$ at either crossing
identifies corotation, whereas the total torque remains
negative because electromagnetic braking is still active.

For the effective-angle sensitivity case shown in
Figure~\ref{fig1:fit}, $\alpha=35.86^\circ$ places
the crossing of $\sigma=100$ at
$t_{\rm obs}\simeq18.4\,{\rm s}$, within the observed dip.
The magnetization subsequently increases from
approximately 101 to 118 over $19$--$38\,{\rm s}$
in the observer frame.
This angle is selected while keeping the fitted engine
solution and the other wind-loading factors fixed.
The comparison with the reference wind prescription
and the conditional interpretation of this geometric
choice are discussed in Section~\ref{sec:4}.

\subsection{Description of the Fermi-GBM observations: The Prompt and extended late-time emission}
\label{scaling}

The LEIA fit in Section~\ref{sec_3.2} determines the spin-down power $L_{\rm sd}(t_{\rm src})$ for the assumed constant X-ray efficiency. We now use that power as the energy supply for local internal shocks and ask what electron injection and cooling histories would reproduce the GBM decay indices in Section~\ref{sec:gbmdata}. The magnetar calculation does not prescribe those histories. During the coasting phase,
the bulk Lorentz factor, $\Gamma$, remains approximately constant,
and the emission radius scales as $R\propto t$
\citep[e.g.,][]{2015PhR...561....1K}.

{ We estimate the comoving magnetic field from the instantaneous local energy density in the emitting region. Let \(L_{\rm diss}=\epsilon_{\rm dis}L_{\rm sd}\) denote the power dissipated into internal energy, where \(\epsilon_{\rm dis}\) is the dissipation efficiency. Up to constant geometrical and shock factors, the local comoving energy density and magnetic field satisfy 

\begin{eqnarray}
e'_{\rm int}\simeq\frac{L_{\rm diss}}{4\pi R^2\Gamma^2c}, \qquad  \frac{B'^2}{8\pi}=\epsilon_B e'_{\rm int}\,.
\end{eqnarray}
We assume that \(\epsilon_{\rm dis}\) and \(\epsilon_B\) remain constant during the intervals analysed. Together with constant \(\Gamma\) and \(R\propto t\), this prescription gives $B'\propto L_{\rm sd}^{1/2}R^{-1} \propto L_{\rm sd}^{1/2}t^{-1}$. The field therefore follows the local dissipated power, without assuming that the cumulative energy injected since the beginning of the burst is retained in the instantaneous emitting region.

In the internal-dissipation scenario, we assume that the electron injection rate follows the engine luminosity, \(\dot N'_e\propto\zeta L_{\rm sd}\), where \(\zeta\) is the fraction of available electrons injected into the non-thermal population. This proportionality assumes a constant conversion between engine power and particle supply. We adopt a single power-law injection function, $Q'(\gamma,t')\equiv d\dot N'_e/d\gamma=Q'_0(t')\gamma^{-p}$ with $\gamma_m\leq\gamma\leq\gamma_{\max}$.  Here, $p>2$ is the power-law index of the injected electron distribution. The power injected into these electrons scales as \(\dot E'_e\propto\epsilon_{\rm eff}L_{\rm sd}\), where \(\epsilon_{\rm eff}=\epsilon_{\rm dis}\epsilon_e\), and constant frame-transformation factors are absorbed into the proportionalities. For ultrarelativistic electrons and negligible upper-cutoff corrections, integration of the injection function gives 

\begin{eqnarray}
\gamma_m\simeq \frac{p-2}{p-1}
\frac{\dot E'_e}{m_ec^2\dot N'_e} \propto \frac{\epsilon_{\rm eff}}{\zeta}\,.
\end{eqnarray}
Here, $m_e$ is the electron rest mass.  Since \(\epsilon_{\rm dis}\) is held constant in our magnetic-field prescription, the temporal evolution of \(\epsilon_{\rm eff}\) is attributed to the fraction \(\epsilon_e\) of dissipated energy transferred to non-thermal electrons.

We interpret the effective time available for cooling, \(t'_{\rm eff}\), as the electron residence time within the magnetized emitting region. Following the physical picture considered by \cite{2006ApJ...653..454P}, a region of effective comoving extent \(\ell'_B\) gives $t'_{\rm eff}\simeq\ell'_B/v'_{\rm adv}$,   where \(v'_{\rm adv}\) is the effective transport speed through that region, evaluated in the same frame. This interpretation requires that the region has been active for at least a residence time and that subsequent synchrotron emission outside it is negligible \citep{2008MNRAS.384...33K}. Over a single residence time, we approximate the magnetic field and electron injection rate by their local values, while allowing both to evolve over the duration of each episode.  More generally, within a timescale estimate, the effective cooling time is limited by the shorter of the comoving residence and dynamical times,

\begin{eqnarray}
t'_{\rm eff}\simeq \min\!\left(t'_{\rm res},t'_{\rm dyn}\right)\,, \qquad  t'_{\rm res}\equiv\frac{\ell'_B}{v'_{\rm adv}}\,, \qquad t'_{\rm dyn}\sim\frac{R}{\Gamma c}\,,
\end{eqnarray}
 provided that the emitting region has been active for at least this interval \citep{2008MNRAS.384...33K}. Our reference calculation adopts the residence-limited regime, \(t'_{\rm res}\ll t'_{\rm dyn}\), so that \(t'_{\rm eff}\simeq t'_{\rm res}\). All these times are measured in the comoving frame. This ordering is an explicit condition of the adopted local approximation; the temporal scalings alone do not establish its absolute normalization.

The cooling Lorentz factor is defined by \(t'_{\rm cool}(\gamma_c)=t'_{\rm eff}\), yielding

\begin{eqnarray}
\gamma_c= \frac{6\pi m_ec} {\sigma_T B'^2t'_{\rm eff}[1+Y(\gamma_c)]}\,.
\end{eqnarray}
Here, \(Y(\gamma)\equiv P'_{\rm IC}(\gamma)/P'_{\rm syn}(\gamma)\) is the ratio of inverse-Compton to synchrotron cooling powers for an electron of Lorentz factor \(\gamma\) and $\sigma_T$ is the Thomson scattering cross-section. For an isotropic synchrotron photon field in the Thomson approximation, $Y_T=\frac{U'_{\rm syn}}{U'_B}$, where $U'_{\rm syn}$ and $U'_B=\frac{B'^2}{8\pi}$ are the local comoving synchrotron photon and magnetic energy densities, respectively. At a given time, \(Y_T\) is independent of the electron Lorentz factor, whereas Klein–Nishina effects can make \(Y(\gamma)\) energy dependent \citep{2009ApJ...703..675N}. The cooling condition therefore involves $Y(\gamma_c)$. Our reference calculation assumes synchrotron-dominated cooling, $Y(\gamma_c)\ll1$. The fast-cooling condition is then $t'_{\rm cool}(\gamma_m)<t'_{\rm eff}$, or equivalently $\gamma_c<\gamma_m$. For approximately steady injection over a residence time, the electron population within the emitting region satisfies $N_e\simeq\dot N'_e t'_{\rm eff}$. This population includes cooled electrons that remain in the magnetized region, rather than only freshly accelerated particles. Thus, the same residence-time prescription enters both the cooling break and the normalization of the synchrotron spectrum. For constant $\Gamma$, the corresponding scalings are
$\nu_m\propto B'\left(\frac{\epsilon_{\rm eff}}{\zeta}\right)^2$, $\nu_c\propto B'^{-3}(t'_{\rm eff})^{-2}$ and $F_{\max}\propto\dot N'_e t'_{\rm eff}B'$.  The temporal evolution of \(t'_{\rm eff}\) is subsequently inferred from the observed cooling-break evolution and is treated as a constraint on the emitting-region structure.

\cite{2025ApJ...994...17D} found that the observed spectral and temporal evolution is consistent with fast-cooling synchrotron emission from internal shocks. Motivated by this interpretation, we use the standard optically thin
synchrotron spectrum for $\nu_c<\nu_m$, at frequencies above the self-absorption turnover and below the high-energy cutoff \citep{1998ApJ...497L..17S}, with the spectral normalization defined as $F_{\max}\equiv F_\nu(\nu_c)$.  For $p>2$, the maximum of $\nu F_\nu$ occurs at $\nu_m$. We therefore identify the observed break and peak energies as $E_{\rm br}\simeq h\nu_c$ and $E_{\rm pk}\simeq h\nu_m$, respectively, where $h$ is Planck's constant.

Integrating the adopted broken power-law synchrotron spectrum,
and neglecting corrections from self-absorption and the
high-energy cutoff, we obtain the approximate bolometric flux
\begin{eqnarray}
F_{\rm bol}\simeq
F_{\max}\left[
\frac{2(p-1)}{p-2}\sqrt{\nu_c\nu_m}
-\frac{5}{4}\nu_c
\right].
\end{eqnarray}
For $\nu_c\ll\nu_m$, this reduces to $F_{\rm bol}\propto F_{\max}\sqrt{\nu_c\nu_m}$. To compare the model with the measured energy flux, we define $F_{\rm GBM}(t)=\int_{\nu_1}^{\nu_2}F_\nu(t)\,d\nu$,
where $\nu_1=(10\,{\rm keV})/h$ and $\nu_2=(1000\,{\rm keV})/h$ are the fixed limits of the observational band. The fraction of the bolometric
synchrotron flux within this band is $f_{\rm GBM}(t)\equiv F_{\rm GBM}(t)/F_{\rm bol}(t)$. Its evolution accounts for changes in the fraction of the spectrum sampled by GBM as the spectral breaks shift.  In the efficient fast-cooling limit, $\nu_c\ll\nu_m$, electrons radiate nearly all their injected energy before leaving the magnetized region, allowing us to approximate the radiative efficiency as constant, $\eta_{\rm rad}\simeq1$.  The approximately steady energy balance gives
$F_{\rm bol}(t)\propto
\eta_{\rm rad}\,\epsilon_{\rm eff}(t)L_{\rm sd}(t)$.
Using $F_{\rm GBM}(t)=f_{\rm GBM}(t)F_{\rm bol}(t)$,
we therefore obtain
$F_{\rm GBM}(t)\propto
\mathcal K(t)\,\epsilon_{\rm eff}(t)L_{\rm sd}(t)$,
where $\mathcal K(t)\equiv
f_{\rm GBM}(t)\eta_{\rm rad}\simeq f_{\rm GBM}(t)$
in the efficient fast-cooling limit.}

For Episode~I, the analytical reference $L_{\rm sd}\propto t^{2/7}$ follows from rising fallback and weak spin evolution inside the light cylinder (Section~\ref{magnetar_scenario}). For Episode~II, we compare a constant-power reference with the numerical LEIA solution over $t=20$--$56\,{\rm s}$, when both GBM breaks are constrained \citep{2025ApJ...994...17D}. We use the published GBM indices without refitting them over this shorter interval. The numerical power ratio is $L_{\rm sd}(56\,{\rm s})/L_{\rm sd}(20\,{\rm s})=0.685$, whereas the GBM flux falls to $(49/13)^{-2.81}\simeq0.024$ of its initial value according to the published decay law. Holding the power fixed isolates the changes required in the emitting region and gives simple analytical scalings for Table~\ref{tab:evolution}. It does not imply a plateau in the LEIA solution or stationary torque equilibrium.

To quantify the effect of this choice, we also use the numerical luminosity, evaluated at $t_{\rm src}=t/(1+z)$ for observer time $t$. For either luminosity history, $\epsilon_{\rm eff}\propto F_{\rm GBM}/(\mathcal K L_{\rm sd})$, $t'_{\rm eff}\propto L_{\rm sd}^{-3/4}t^{3/2}\nu_c^{-1/2}$, and $\zeta\propto(F_{\rm GBM}/\mathcal K)L_{\rm sd}^{-3/4}t^{-1/2}\nu_m^{-1/2}$. We use the same GBM observables and $\mathcal K(t)$ in both cases. Normalizing each history to its value at 20~s, the numerical solution gives $\epsilon_{\rm eff}$ larger by a factor of 1.46 and both $\zeta$ and $t'_{\rm eff}$ larger by a factor of 1.33 at 56~s relative to the constant-power reference. For a weakly varying band fraction, the net declines in $\epsilon_{\rm eff}$ and $\zeta$ are therefore less steep but persist. The scalings below use the reference branches and central GBM indices; Table~\ref{tab:evolution} gives their propagated uncertainties.

\subsubsection{Episode I: Prompt emission}
{ During the pre-dip decay interval of Episode~I, we adopt \(L_{\rm sd}\propto t^{2/7}\) under the conditions specified above. The local magnetic-field prescription introduced above therefore gives $B'\propto L_{\rm sd}^{1/2}t^{-1}\propto t^{-6/7}$. For synchrotron-dominated cooling, the cooling frequency satisfies $\nu_c\propto B'^{-3}(t'_{\rm eff})^{-2}
\propto t^{18/7}(t'_{\rm eff})^{-2}$.  Identifying the observed break energy with \(h\nu_c\), its measured evolution, $\nu_c\propto\tau^{-1.30}$, requires $t'_{\rm eff}\propto t^{9/7}\tau^{0.65}$. The corresponding cooling Lorentz factor evolves as $\gamma_c\propto B'^{-2}(t'_{\rm eff})^{-1} \propto t^{3/7}\tau^{-0.65}$.  This residence-time evolution is inferred from the observed cooling break within the adopted magnetic-field prescription; it is not an independent prediction of the magnetar dynamics. Similarly, identifying $E_{\rm pk}\simeq h\nu_m$ gives $\nu_m\propto\tau^{-0.31}$. Since $\nu_m\propto B'\gamma_m^2$, we obtain $\gamma_m\propto \left(\frac{\nu_m}{B'}\right)^{1/2} \propto t^{3/7}\tau^{-0.155}$.   For our injection distribution, this implies $\frac{\epsilon_{\rm eff}}{\zeta} \propto t^{3/7}\tau^{-0.155}$.   The observed band-integrated flux, \(F_{\rm GBM}\propto\tau^{-0.71}\), together with \(F_{\rm GBM}\propto\mathcal K\epsilon_{\rm eff}L_{\rm sd}\), then yields
\begin{eqnarray}
\epsilon_{\rm eff,I}\propto
\mathcal K_{\rm I}^{-1}t^{-2/7}\tau^{-0.71},
\qquad
\zeta_{\rm I}\propto
\mathcal K_{\rm I}^{-1}t^{-5/7}\tau^{-0.555}.
\end{eqnarray}
These relations retain the possible evolution of the band
fraction through $\mathcal K_{\rm I}\simeq f_{\rm GBM,I}$. Here, the subscript ${\rm I}$ denotes quantities associated with Episode I. Using \(\dot N'_e\propto\zeta_{\rm I}t^{2/7}\) and the residence time derived above, the spectral normalization becomes $F_{\max}\propto
\dot N'_e t'_{\rm eff}B' \propto\zeta_{\rm I}t^{5/7}\tau^{0.65} \propto\mathcal K_{\rm I}^{-1}\tau^{0.095}$. Consequently, at a fixed observing frequency, the asymptotic synchrotron light curves satisfy
\begin{eqnarray}
F_\nu\propto\mathcal K_{\rm I}^{-1}
\begin{cases}
\tau^{0.5283}, & \nu<\nu_c,\\[2pt]
\tau^{-0.555}, & \nu_c<\nu<\nu_m,\\[2pt]
\tau^{-0.400-0.155p}, & \nu>\nu_m.
\end{cases}
\end{eqnarray}
Each expression applies while the observing frequency remains within the indicated spectral segment, above self-absorption and below the high-energy cutoff. These monochromatic light curves are distinct from the band-integrated GBM flux used to infer $\epsilon_{\rm eff,I}$.}

\subsubsection{Episode II: The extended late-time emission}

For the Episode~II reference branch, $B'\propto t^{-1}$. For synchrotron-dominated cooling, the cooling frequency therefore satisfies $\nu_c\propto B'^{-3}(t'_{\rm eff})^{-2}\propto t^3(t'_{\rm eff})^{-2}$. Identifying the observed break energy with $h\nu_c$, we infer $\nu_c\propto\tau^{-0.59}$. Combined with
$\nu_c\propto t^3(t'_{\rm eff})^{-2}$, this implies
$t'_{\rm eff}\propto t^{3/2}\tau^{0.295}$. The observed peak-energy evolution, \(E_{\rm pk}\propto\tau^{-1.19}\), implies $\gamma_m\propto \left(\frac{\nu_m}{B'}\right)^{1/2} \propto t^{1/2}\tau^{-0.595}$. For the adopted injection distribution, we therefore obtain $\frac{\epsilon_{\rm eff}}{\zeta} \propto t^{1/2}\tau^{-0.595}$.

Using the measured band-integrated flux, \(F_{\rm GBM}\propto\tau^{-2.81}\), and \(F_{\rm GBM}\propto\mathcal K\epsilon_{\rm eff}L_{\rm sd}\), the inferred injection parameters satisfy
\begin{eqnarray}
\label{eq:episodeII_injection}
\epsilon_{\rm eff,II}\propto
\mathcal K_{\rm II}^{-1}\tau^{-2.81},
\qquad
\zeta_{\rm II}\propto
\mathcal K_{\rm II}^{-1}t^{-1/2}\tau^{-2.215}.
\end{eqnarray}
As in Episode I, these relations retain the possible evolution of the band fraction through $\mathcal K_{\rm II}\simeq f_{\rm GBM,II}$. Here, the subscript ${\rm II}$ denotes quantities associated with Episode II.  Since $\dot N'_e\propto\zeta_{\rm II}$, the spectral normalization evolves as $F_{\max}\propto \dot N'_e t'_{\rm eff}B' \propto\zeta_{\rm II}t^{1/2}\tau^{0.295} \propto\mathcal K_{\rm II}^{-1}\tau^{-1.920}$. The corresponding asymptotic light curves at a fixed observing frequency are
\begin{eqnarray}
F_\nu\propto\mathcal K_{\rm II}^{-1}
\begin{cases}
\tau^{-1.7233}, & \nu<\nu_c,\\[2pt]
\tau^{-2.215}, & \nu_c<\nu<\nu_m,\\[2pt]
\tau^{-1.620-0.595p}, & \nu>\nu_m.
\end{cases}
\end{eqnarray}
These expressions apply while the observing frequency remains in the indicated spectral segment, above self-absorption and below the high-energy cutoff, and while the fast-cooling ordering is maintained.   These scalings describe Episode II under the efficient fast-cooling approximation and the assumption that its
observed emission is dominated by ongoing local dissipation. As $\nu_c$ approaches $\nu_m$, the approximation $\eta_{\rm rad}\simeq1$ and the simplified bolometric scaling require reassessment. A contribution from high-latitude emission could also modify the interpretation and is not determined by this temporal-scaling analysis.

\section{Discussion}\label{sec:4}

Table~\ref{tab:evolution} summarizes the temporal scalings for the two emission
episodes under the assumptions introduced in Section~\ref{scaling}. { The magnetic field follows the instantaneous local dissipated power, while a common electron residence time determines both the cooling break and the electron population within the emitting region. The observed spectral evolution
constrains this residence time and the ratio $\epsilon_{\rm eff}/\zeta$, whereas the band-integrated flux, combined with the engine luminosity, constrains $\mathcal K\epsilon_{\rm eff}$. These relations do not independently determine $\mathcal K\simeq f_{\rm GBM}$, so the individual injection histories remain conditional on the evolving band fraction, with $\eta_{\rm rad}\simeq1$ held constant.

A direct distinction between the two episodes is provided by the evolution of the spectral-break ratio. During Episode I, $\nu_c/\nu_m\propto\tau^{-0.99\pm0.13}$, indicating an increasing separation between the cooling and injection frequencies. During Episode II, $\nu_c/\nu_m\propto\tau^{0.60\pm0.21}$, indicating that the two frequencies approach one another. Thus, within the adopted synchrotron interpretation, the dip separates intervals with different cooling evolution: the first moves further into the fast-cooling regime, whereas the second approaches marginal fast cooling. These temporal scalings do not establish a crossing into slow cooling, nor do they determine an instantaneous discontinuity in the physical parameters at the dip.

The formal timing uncertainty of the magnetar solution allows
compatibility between the dip and the propeller--accretion
transition (Section~\ref{sec_3.2}), where the magnetospheric
radius crosses the corotation radius.
During the propeller phase, the rotating magnetosphere
transfers angular momentum to the surrounding material,
allowing some of it to be expelled.
As $r_m$ approaches $r_c$, the accretion torque in the
adopted prescription approaches zero and the centrifugal
barrier weakens. This transition does not by itself imply
equilibrium of the total stellar torque.
Its temporal association with the dip motivates a possible
connection between the evolution of the central engine
and the change in radiative conditions.

Within the local-emission interpretation of Episode II,
the observed flux and spectral evolution constrain
$\epsilon_{\rm eff}$ and $\zeta$ through Eq.~(\ref{eq:episodeII_injection}).
For a weakly varying GBM band fraction, both decrease
during this episode, indicating reduced energy transfer
to non-thermal electrons and a smaller fraction of
electrons entering the accelerated population.
Since $\epsilon_{\rm dis}$ is constant, the evolution of
$\epsilon_{\rm eff}=\epsilon_{\rm dis}\epsilon_e$
reflects changes in $\epsilon_e$.
These are conditional inferences about the injection
history; their physical connection to the engine
transition remains to be established.

For the adopted electron injection distribution, the minimum Lorentz factor satisfies $\gamma_m\propto\frac{\epsilon_{\rm eff}}{\zeta}
\propto t^{1/2}\tau^{-0.595}$ during Episode II. The common factor \(\mathcal K_{\rm II}^{-1}\) cancels from this ratio, so its evolution follows directly from the measured peak energy and the adopted magnetic-field evolution. Together with the effective residence time inferred from the cooling break, this provides a description of the spectral evolution after the dip. However, the scalings derived on either side of the dip do not calculate its depth, duration, or recovery. The dip therefore coincides with a transition in radiative evolution, while its dynamical origin and the contribution of high-latitude emission remain open.

The propeller--accretion transition may alter the baryon
loading of the outflow and hence its magnetization.
The magnetization in Eq.~(\ref{sigma}) increases when the
outflow mass-loss rate decreases faster than the spin-down
luminosity. At constant luminosity, any decrease in that
mass-loss rate would increase the magnetization.
If this evolution also modifies the magnetic conditions
at the dissipation site, it could affect the efficiency
of non-thermal electron acceleration.
The inferred decline in $\epsilon_{\rm eff}$ and $\zeta$,
conditional on a weakly varying GBM band fraction, could
be consistent with such a change. However, these quantities
describe energy transfer to non-thermal electrons and
their injection fraction, rather than the total baryon
loading, and therefore do not independently determine
the magnetization.

 We tested the sensitivity to incomplete surface accretion by setting $\dot M_{\nu,\rm acc}=0$ only while $r_{\rm m}>r_{\rm c}$ and retaining the nominal wind prescription otherwise. With the fitted spin evolution and $\alpha=35.86^\circ$ fixed, the first $\sigma=100$ crossing moves from 18.4 to approximately 11.0~s (observer frame). This limiting test changes only the wind loading; it does not recalculate the torques. The nominal propeller phase ends before the dip, so suppressing accretion only in that phase leaves $\sigma$ during the dip unchanged. Continued mass loss from the disk could also change the latter value.

The effective-angle prescription in Eq.~(\ref{Pc_geometry})
illustrates the sensitivity of the inferred magnetization to
wind loading. With the nominal LEIA engine solution fixed,
requiring $\sigma=100$ at observer times within the dip,
$17.264$--$19.604\,{\rm s}$, gives
$\alpha\simeq35.3^\circ$--$36.3^\circ$.
A single constant angle $\alpha=35.86^\circ$
($P_c\simeq1.617\,{\rm ms}$) places the crossing at
$t_{\rm obs}=18.4\,{\rm s}$ and gives $\sigma\simeq97.5$
and $101.9$ at the beginning and end of the dip, respectively.
Using $\sin^2\theta_{\rm open}=R_{\rm ns}/r_{\rm m}$ gives
$\theta_{\rm open}/2\simeq25.8^\circ$ during this interval,
so the effective angle could correspond to a constant
obliquity $\chi\simeq36^\circ$ within this geometric prescription.
The quoted angle range maps the dip interval; it is not a
statistical confidence interval. This construction shows that
moderate changes in the centrifugal geometry can place the
magnetization near $10^2$ during the dip. Because the angle is
selected using that timing, the correspondence is conditional
and is not an independent prediction of the LEIA fit.}

Time-resolved polarization measurements provide an additional
constraint on the emission scenario.
\cite{2025A&A...701A.172G} report upper limits during the initial
intervals and a lower limit of 49\% at the $1\sigma$ level during
$19$--$38\,{\rm s}$, which they interpret as possible evidence
for a transition from photospheric to synchrotron-dominated emission.

During this interval, the effective-angle sensitivity
case shown in Figure~\ref{fig1:fit} gives
$\sigma\simeq101$--$118$, whereas the reference wind
prescription gives $\sigma\simeq53$--$66$.
In the illustrated case, the higher-polarization interval
follows the crossing of $\sigma=100$ near the dip.
However, the polarization data do not independently
determine this threshold or the obliquity. Polarization depends on field ordering, viewing geometry,
and the relative contributions of different components.
The wind magnetization determines neither the field ordering
nor the residual magnetization at the emission site, and
our model does not predict the polarization fraction.

The energy-dependent decays reported by \cite{2025NSRev..12E.401S} for LEIA and GECAM-B/GECAM-C provide a further test of the radiative interpretation.  A quantitative comparison requires applying the same band-integration
procedure used for GBM to each instrument, using the corresponding
energy range, observational intervals, and time origin.   In particular, the movement of \(\nu_c\) and \(\nu_m\) through a band can modify its decay relative to the asymptotic monochromatic scalings. { The evolution of $\mathcal K$ must also be treated consistently with the adopted spectrum and radiative efficiency. The present derivation therefore does not establish quantitative agreement with the individual LEIA and GECAM decay indices.}

\textbf{Late-time radiative scalings}. For the idealized late-time corotation-tracking branch, we consider $L_{\rm sd}\propto t^{-50/21}$. { Retaining the local magnetic-field prescription and the assumptions of Section \ref{scaling} gives $B'\propto L_{\rm sd}^{1/2}t^{-1}\propto t^{-46/21}$.  The electron injection rate and population within the magnetized region then satisfy $\dot N'_e\propto\zeta\,t^{-50/21}$, and  $N_e\propto\zeta\,t^{-50/21}t'_{\rm eff}$, respectively.  For $p>2$, the minimum Lorentz factor remains $\gamma_m\propto\epsilon_{\rm eff}/\zeta$, yielding $\nu_m\propto t^{-46/21} \left(\epsilon_{\rm eff}/\zeta\right)^2$.   Under the same synchrotron-dominated cooling approximation, the cooling Lorentz factor and frequency evolve as $\gamma_c\propto t^{92/21}(t'_{\rm eff})^{-1}$ and $\nu_c\propto t^{46/7}(t'_{\rm eff})^{-2}$, respectively. The spectral normalization follows $F_{\max}\propto\dot N'_e t'_{\rm eff}B' \propto\zeta\,t^{-32/7}t'_{\rm eff}$.  Consequently, at a fixed observing frequency satisfying $\nu_c<\nu<\nu_m$, $F_\nu\propto F_{\max}\nu_c^{1/2} \propto\zeta\,t^{-9/7}$.  The explicit residence-time dependence cancels in this spectral segment, although \(t'_{\rm eff}\) still determines the cooling-break position and the validity of the assumed spectral ordering.

These relations provide a conditional extension of the radiative prescription to the late-time engine branch. The evolution of \(\epsilon_{\rm eff}\), \(\zeta\), and $t'_{\rm eff}$ in this interval is not independently determined here, and the relations inferred for the preceding episode are not automatically extrapolated into it. In particular, a decay \(F_\nu\propto t^{-9/7}\) would additionally require constant \(\zeta\), continued fast cooling, and an observing frequency remaining between \(\nu_c\) and \(\nu_m\). A comparison with a measured band-integrated light curve must account for the evolving spectral breaks and the instrumental energy range.}

\subsection{Previous Models of GRB 230307A and Comparison with the Present Scenario}

GRB 230307A has been extensively studied in the literature, with several works focusing on its temporal and spectral properties across multiple energy bands. In particular, previous analyses have emphasized the complex light-curve morphology, including the presence of a dip separating two emission episodes, as well as the steep temporal decay observed after this feature. These studies have generally been interpreted in terms of a magnetar model evoking
 emission in distinct internal dissipation processes and synchrotron forward-shock scenarios \citep{2023ApJ...954L..29D, 2024Natur.626..737L, 2024ApJ...964L...9W, 2024ApJ...963L..26Z, 2024MNRAS.529L..67D, 2025ApJ...994...17D}.

\cite{2023ApJ...954L..29D} explored several precursor models to account for the high luminosity and long duration of this event. Despite uncertainties on the distance scale, pre-merger resonant shattering flares were identified as a plausible explanation, requiring a NS progenitor with a strong core magnetic field of $B \gtrsim 10^{15}\,{\rm G}$. Alternatively, the authors proposed that post-merger rapidly rotating millisecond pulsars could power high-luminosity precursors, naturally explaining the extended late-time emission and favoring stiff equations of state (EOS) that allow the formation of stable supramassive NSs. Using James Webb Space Telescope (JWST) observations obtained 29 and 61 days after the burst, \cite{2024Natur.626..737L} reported an emission line at $2.15\,\mu$m, which they interpreted as tellurium. They also reported a very red continuum, with most of the emission emerging in the mid-infrared, consistent with lanthanide-rich ejecta. Together, the candidate tellurium line and the red continuum support heavy-element nucleosynthesis in a compact object merger. \cite{2024ApJ...964L...9W} proposed that the remnant of GRB 230307A is a newborn magnetar formed in a NS–white dwarf merger. Similarly, \cite{2024ApJ...963L..26Z} investigated the very early plateau followed by a sharp decline observed by LEIA in the context of a magnetar wind with gradual magnetic dissipation. They argued that the presence of an X-ray plateau is a strong indicator of a magnetar central engine, with evolving radiation efficiency. From an afterglow perspective, \cite{2024ApJ...962L..37D} modeled optical and X-ray emission, as well as Fermi-LAT upper limits, using structured jet scenarios within a synchrotron framework. Their results indicate a very low circumburst density $n \sim 10^{-5} - 10^{-4}\,{\rm cm^{-3}}$, consistent with a compact stellar merger origin. In addition, \cite{2024MNRAS.529L..67D} analyzed the jet composition and concluded that the outflow is dominated by Poynting-flux, based on the absence of detectable thermal emission. Focusing on prompt emission, \cite{2025ApJ...994...17D} performed a detailed temporal and spectral analysis of the Fermi-GBM data. They found that both the main episode and the extended emission are better described by a physically motivated Double Smoothly Broken Power Law (DSBPL) model rather than standard empirical functions. The inferred spectral evolution is consistent with synchrotron radiation in the fast-cooling regime, whereas the late-time steep decay was attributed to high-latitude emission following dissipation episodes. A comprehensive analysis of LEIA and GECAM-B/GECAM-C data was presented by \cite{2025NSRev..12E.401S}, who showed that both the prompt emission and host galaxy properties are consistent with a compact object merger leading to a magnetar central engine.   Finally, \cite{2025A&A...701A.172G} performed a time-resolved polarimetric study with AstroSat/CZTI, reporting upper limits during the initial intervals and evidence for higher polarization during 19--38\,s.

{ While these approaches successfully reproduce several observational properties of GRB 230307A, they generally adopt a phenomenological description of the temporal evolution and do not explicitly investigate the possible dynamical role of the interaction between the magnetosphere and the fallback accretion flow. In particular, although several models invoke a magnetar central engine, the potential connection between the evolution of the magnetospheric radius and the observed dip has received comparatively little attention.

Within this context, our contribution is to connect the luminosity evolution of a fallback-accreting magnetar with a local synchrotron description of the two GBM emission episodes. The magnetar solution supplies the engine luminosity, while the radiative prescription relates the magnetic field to the instantaneous dissipated power. We adopt a single power-law electron injection distribution with \(p>2\) and use the same effective electron residence time to determine both the cooling break and the population within the magnetized emitting region. This provides an explicit connection between the engine power, electron injection, and spectral evolution.

Using the observed temporal evolution of the spectral breaks
and the band-integrated flux, we infer the required evolution
of $t'_{\rm eff}$, $\epsilon_{\rm eff}$, and $\zeta$, retaining
the dependence on the evolving band fraction through
$\mathcal K\simeq f_{\rm GBM}$ under the constant-efficiency
approximation $\eta_{\rm rad}\simeq1$.  Within this interpretation, Episode I evolves further into fast cooling, whereas Episode II approaches marginal fast cooling. These results specify the emitting-region and injection histories required to accommodate the GBM trends under the stated assumptions; they do not constitute an independent dynamical prediction of those histories.

The transition identified in the magnetar solution motivates a possible physical connection with the observed dip. Our radiative analysis establishes that the dip separates intervals with different spectral evolution, but does not determine its detailed temporal profile or uniquely identify the dissipation mechanism. The resulting framework provides conditional synchrotron scalings that can be tested through band-integrated light curves and polarization modelling. Quantitative agreement with the individual LEIA and GECAM decay indices, and the relative importance of local and high-latitude emission, remain to be established.}

\subsection{Comparison with the sGRB population within the magnetar framework}
Extensive population studies and detailed modeling of individual events provide substantial evidence supporting the magnetar scenario as a progenitor for GRBs \citep[e.g.,][]{Troja2007,Lyons2010,Rowlinson2010,ber13,Rowlinson2013,Rowlinson2014,lu14,Rea2015,Lu2015,li18,stratta2018,Becerra2019,2021ApJ...918...12F,Zou2022}. For instance, \citet{ber13} demonstrated that the late-time activity, characterized by plateau and precursor emissions, observed in eight Swift-BAT-detected bursts with known redshifts is challenging to explain with conventional accretion-driven models unless the central engine is a newly formed magnetar. Similarly, \citet{lu14} analyzed a sample of 214 bursts, including nine sGRBs, with established redshifts, finding that the data are consistent with magnetar predictions for a significant fraction, though not all, of the population. Additionally, \citet{li18} conducted a systematic analysis of Swift-XRT light curves for 101 bursts with known redshifts that exhibit plateau features, and found that 20\% of the sample is well-described by the magnetar framework.

\begin{figure}
{ \centering
\resizebox*{0.51\textwidth}{0.4\textheight}
{\includegraphics{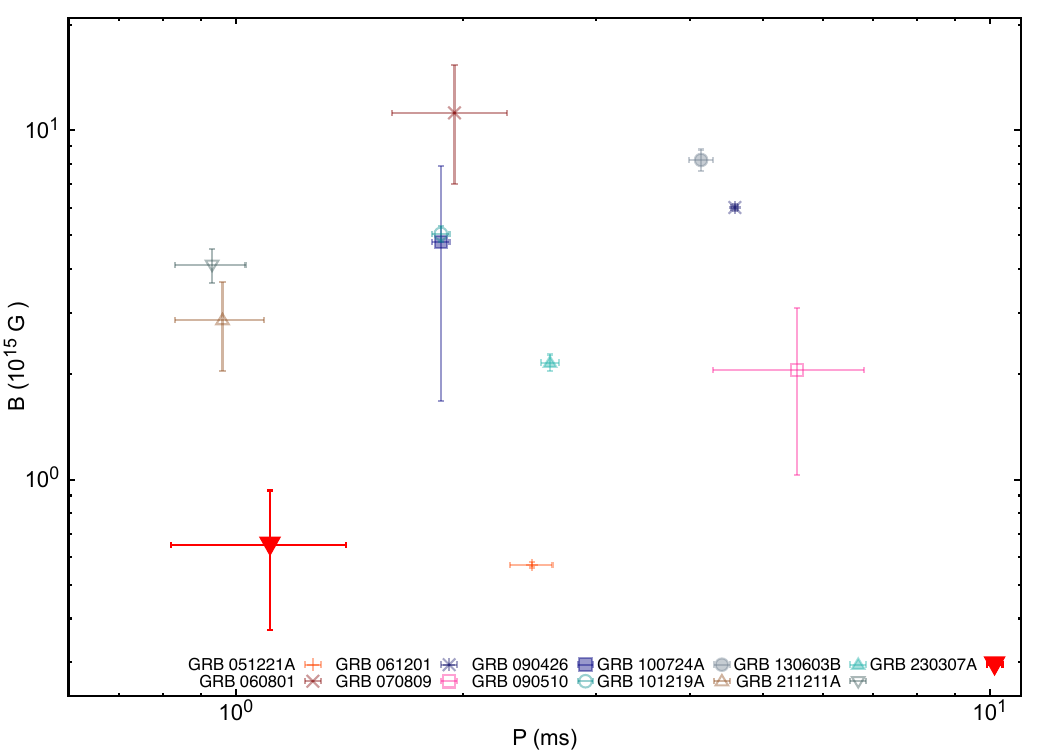}}
\resizebox*{0.51\textwidth}{0.4\textheight}
{\includegraphics{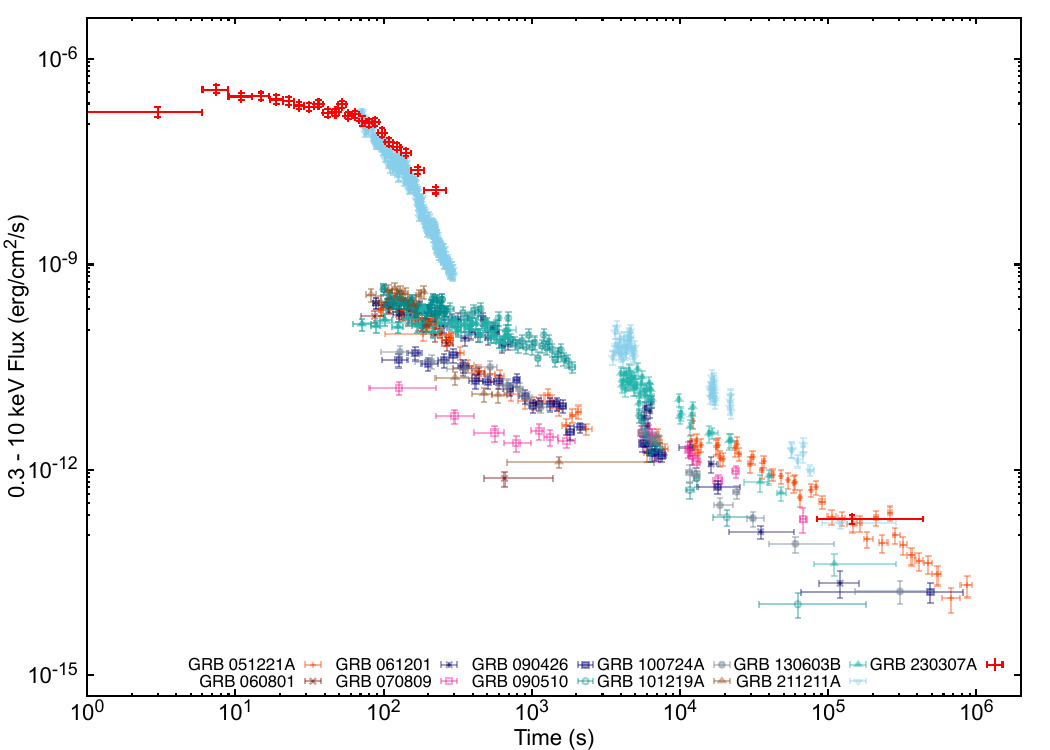}}
}
\caption{Comparison between GRB 230307A and other short bursts. Left: Initial spin period ($P$) vs. spin-down magnetic field ($B$) for a sample of sGRBs adapted from \citet{lu14}.  The parameters for GRB 230307A correspond to best-fit values derived from modelling the LEIA soft X-ray light curve, assuming a millisecond magnetar model with accretion. Right: Swift-XRT X-ray light curves, including GRB 230307A. All data sets cover the 0.3 - 10 keV energy range, with the exception of GRB 230307A prior to 300 s, which utilizes LEIA data in the 0.5 - 4 keV band.}
 \label{fig3:magnetar}
\end{figure}

Comparison between GRB 230307A and other short bursts. The left-hand panel of Figure \ref{fig3:magnetar} displays the initial spin period ($P$) vs. spin-down magnetic field ($B$) for a sample of sGRBs adapted from \cite{lu14}.  The parameters for GRB 230307A correspond to best-fit values derived from modelling the LEIA soft X-ray light curve, assuming a millisecond magnetar model with accretion. As illustrated in this figure, the best-fit values fall within the typical range of the sGRB distribution.
 The right-hand panel of Figure~\ref{fig3:magnetar} compares the observed X-ray light curves of the sample, including GRB~230307A.   All data sets cover the 0.3 - 10 keV energy range, with the exception of GRB 230307A prior to 300 s, which utilizes LEIA data in the 0.5 - 4 keV band.  GRB~230307A exhibits particularly bright observed X-ray emission within this sample, although differences in distance and energy coverage preclude a direct comparison of intrinsic luminosities from these flux curves alone.

\section{Summary}\label{sec_5}

We investigated GRB 230307A, an exceptionally bright long
GRB associated with a compact binary merger and kilonova
emission, within a fallback-accreting magnetar framework.
The central premise of this scenario is that the merger
leaves a rapidly rotating, strongly magnetized NS whose spin evolution is influenced by returning
material. The resulting electromagnetic spin-down power
provides the energy source for the emission considered here.

Modelling the soft X-ray LEIA observations yields a magnetic
field of $B=(0.65\pm0.28)\times10^{15}\,{\rm G}$, an initial
spin period of $P=(1.11\pm0.39)\,{\rm ms}$, and a fallback
timescale of $t_{\rm fb}=43.8\pm3.3\,{\rm s}$.
The quoted errors are formal local covariance estimates.
These results are conditional on the stellar properties,
fallback prescription, and geometrical assumptions used
in the model. The inferred evolution includes an initial
propeller phase followed by the onset of accretion as
the magnetospheric radius approaches the corotation
radius. The inferred crossing time,
$t_{\rm cr,obs}=13.9\pm3.6\,{\rm s}$, is compatible with the
$17.264$--$19.604\,{\rm s}$ dip interval within the formal
uncertainties. This timing comparison does not identify the cause of the dip.

We connected this engine evolution to the GBM observations
through a local synchrotron prescription in which the
magnetic field follows the instantaneous dissipated power.
For constant bulk Lorentz factor, dissipation efficiency,
and magnetic energy fraction, together with $R\propto t$,
the idealized reference branches give $B'\propto t^{-6/7}$
for Episode I and $B'\propto t^{-1}$ for Episode II. These
powers are conditional analytical approximations; the general
relations in Section~\ref{scaling} retain the full numerical
engine luminosity.
A common effective electron residence time determines
both the cooling break and the electron population within
the magnetized emitting region. The observed spectral
and flux evolution then constrains the required residence
time and electron injection histories, as summarized in
Table~\ref{tab:evolution}.
The individual evolutions of $\epsilon_{\rm eff}$ and
$\zeta$ remain conditional on the band fraction through
$\mathcal K\simeq f_{\rm GBM}$ in the efficient
fast-cooling approximation.

The two episodes exhibit opposite trends in the separation
of the synchrotron breaks:
$\nu_c/\nu_m\propto\tau^{-0.99\pm0.13}$ before the dip
and $\nu_c/\nu_m\propto\tau^{0.60\pm0.21}$ afterward,
where $\tau=t-7\,{\rm s}$.
Within the synchrotron interpretation, Episode I moves
further into fast cooling, whereas Episode II evolves
toward marginal fast cooling. The dip therefore separates
intervals with different radiative evolution.
The contribution of high-latitude emission, particularly
during Episode II, remains to be determined.

Within the local-emission interpretation of Episode II,
a weakly varying GBM band fraction implies a decline
in both the energy transferred to non-thermal electrons
and the fraction of electrons entering the accelerated
population. These histories are inferred from the GBM indices; the LEIA fit does not predict how the transition affects the emitting electrons. A sensitivity calculation with the
LEIA engine solution fixed shows that an effective centrifugal
angle $\alpha\simeq36^\circ$ can place $\sigma\simeq100$
during the dip. The angle is chosen to reproduce this timing. Whether this is the first $\sigma=100$ crossing also depends on how much fallback reaches the star during the propeller phase.
The inferred electron-injection parameters do not independently
determine the baryon loading or magnetization, and the present
model does not predict the magnetic-field geometry or polarization.

Taken together, the soft X-ray modelling and the conditional
synchrotron interpretation of the GBM emission support a
fallback-accreting magnetar as a viable central engine.
Within this scenario, the merger remnant survives as a
NS throughout the emission attributed to its
spin-down power. This provides a physical interpretation
involving a long-lived remnant, although the present
analysis does not uniquely establish its nature or exclude
alternative central-engine models.

\section*{ACKNOWLEDGEMENTS}

NF  acknowledges  financial  support  from UNAM-DGAPA-PAPIIT  through  grant  IN112525. This work made use of data supplied by the UK Swift Science Data Centre at the University of Leicester.

\section*{DATA AVAILABILITY}

This study uses previously published observations.

\bibliographystyle{mnras}
\bibliography{Bib_GRB160816A-GRB131108A}

@ARTICLE{1998ApJ...497L..17S,
   author = {{Sari}, R. and {Piran}, T. and {Narayan}, R.},
    title = "{Spectra and Light Curves of Gamma-Ray Burst Afterglows}",
  journal = {\apjl},
   eprint = {arXiv:astro-ph/9712005},
     year = 1998,
    month = apr,
   volume = 497,
    pages = {L17},
      doi = {10.1086/311269},
   adsurl = {http://adsabs.harvard.edu/abs/1998ApJ...497L..17S}
}

@ARTICLE{1995ApJ...455L.143S,
   author = {{Sari}, R. and {Piran}, T.},
    title = "{Hydrodynamic Timescales and Temporal Structure of Gamma-Ray Bursts}",
  journal = {\apjl},
   eprint = {astro-ph/9508081},
     year = 1995,
    month = dec,
   volume = 455,
    pages = {L143},
      doi = {10.1086/309835},
   adsurl = {http://adsabs.harvard.edu/abs/1995ApJ...455L.143S}
}

@ARTICLE{1992Natur.357..472U,
   author = {{Usov}, V.~V.},
    title = "{Millisecond pulsars with extremely strong magnetic fields as a cosmological source of gamma-ray bursts}",
  journal = {\nat},
     year = 1992,
    month = jun,
   volume = 357,
    pages = {472-474},
      doi = {10.1038/357472a0},
   adsurl = {http://adsabs.harvard.edu/abs/1992Natur.357..472U}
}

@ARTICLE{2006ARA&A..44..507W,
   author = {{Woosley}, S.~E. and {Bloom}, J.~S.},
    title = "{The Supernova Gamma-Ray Burst Connection}",
  journal = {\araa},
   eprint = {astro-ph/0609142},
     year = 2006,
    month = sep,
   volume = 44,
    pages = {507-556},
      doi = {10.1146/annurev.astro.43.072103.150558},
   adsurl = {http://adsabs.harvard.edu/abs/2006ARA\%26A..44..507W}
  }

@INBOOK{2012grbu.book..169H,
   author = {{Hjorth}, J. and {Bloom}, J.~S.},
    title = "{The Gamma-Ray Burst - Supernova Connection}",
booktitle = {Chapter 9 in ''Gamma-Ray Bursts'', Cambridge Astrophysics Series 51,  eds.~C.~Kouveliotou, R.~A.~M.~J.~Wijers and S.~Woosley, Cambridge University Press (Cambridge), p.~169-190},
     year = 2012,
    month = nov,
    pages = {169-190},
   adsurl = {http://adsabs.harvard.edu/abs/2012grbu.book..169H}
}

@ARTICLE{2003Natur.423..847H,
   author = {{Hjorth}, J. and {Sollerman}, J. and {M{\o}ller}, P. and {Fynbo}, J.~P.~U. and 
	{Woosley}, S.~E. and {Kouveliotou}, C. and {Tanvir}, N.~R. and 
	{Greiner}, J. and {Andersen}, M.~I. and {Castro-Tirado}, A.~J. and et al. },
    title = "{A very energetic supernova associated with the {$\gamma$}-ray burst of 29 March 2003}",
  journal = {\nat},
   eprint = {astro-ph/0306347},
     year = 2003,
    month = jun,
   volume = 423,
    pages = {847-850},
      doi = {10.1038/nature01750},
   adsurl = {http://adsabs.harvard.edu/abs/2003Natur.423..847H}
}

@ARTICLE{2000ApJ...545..807K,
   author = {{Kobayashi}, S.},
    title = "{Light Curves of Gamma-Ray Burst Optical Flashes}",
  journal = {\apj},
   eprint = {astro-ph/0009319},
     year = 2000,
    month = dec,
   volume = 545,
    pages = {807-812},
      doi = {10.1086/317869},
   adsurl = {http://adsabs.harvard.edu/abs/2000ApJ...545..807K}
}

@ARTICLE{2003ApJ...597..455K,
   author = {{Kobayashi}, S. and {Zhang}, B.},
    title = "{Early Optical Afterglows from Wind-Type Gamma-Ray Bursts}",
  journal = {\apj},
   eprint = {astro-ph/0304086},
     year = 2003,
    month = nov,
   volume = 597,
    pages = {455-458},
      doi = {10.1086/378283},
   adsurl = {http://adsabs.harvard.edu/abs/2003ApJ...597..455K}
}

@ARTICLE{2013ApJ...763...71A,
       author = {{Ackermann}, M. and {Ajello}, M. and {Asano}, K. and {Baldini}, L. and {Barbiellini}, G. and {Baring}, M.~G. and {Bastieri}, D. and {Bellazzini}, R. and {Blandford}, R.~D. and {Bonamente}, E. and {Borgland}, A.~W. and {Bottacini}, E. and {Bregeon}, J. and {Brigida}, M. and {Bruel}, P. and {Buehler}, R. and {Buson}, S. and {Caliandro}, G.~A. and {Cameron}, R.~A. and {Caraveo}, P.~A. and {Cecchi}, C. and {Charles}, E. and {Chaves}, R.~C.~G. and {Chekhtman}, A. and {Chiang}, J. and {Ciprini}, S. and {Claus}, R. and {Cohen-Tanugi}, J. and {Conrad}, J. and {Cutini}, S. and {D'Ammando}, F. and {de Angelis}, A. and {de Palma}, F. and {Dermer}, C.~D. and {Silva}, E. do Couto e. and {Drell}, P.~S. and {Drlica-Wagner}, A. and {Favuzzi}, C. and {Fegan}, S.~J. and {Focke}, W.~B. and {Franckowiak}, A. and {Fukazawa}, Y. and {Fusco}, P. and {Gargano}, F. and {Gasparrini}, D. and {Gehrels}, N. and {Giglietto}, N. and {Giordano}, F. and {Giroletti}, M. and {Glanzman}, T. and {Godfrey}, G. and {Granot}, J. and {Greiner}, J. and {Grenier}, I.~A. and {Grove}, J.~E. and {Guiriec}, S. and {Hadasch}, D. and {Hanabata}, Y. and {Hayashida}, M. and {Hays}, E. and {Hughes}, R.~E. and {Jackson}, M.~S. and {Jogler}, T. and {J{\'o}hannesson}, G. and {Johnson}, A.~S. and {Kn{\"o}dlseder}, J. and {Kocevski}, D. and {Kuss}, M. and {Lande}, J. and {Larsson}, S. and {Latronico}, L. and {Longo}, F. and {Loparco}, F. and {Lovellette}, M.~N. and {Lubrano}, P. and {Mazziotta}, M.~N. and {McEnery}, J.~E. and {Mehault}, J. and {M{\'e}sz{\'a}ros}, P. and {Michelson}, P.~F. and {Mitthumsiri}, W. and {Mizuno}, T. and {Monte}, C. and {Monzani}, M.~E. and {Moretti}, E. and {Morselli}, A. and {Moskalenko}, I.~V. and {Murgia}, S. and {Naumann-Godo}, M. and {Norris}, J.~P. and {Nuss}, E. and {Nymark}, T. and {Ohno}, M. and {Ohsugi}, T. and {Omodei}, N. and {Orienti}, M. and {Orlando}, E. and {Paneque}, D. and {Perkins}, J.~S. and {Pesce-Rollins}, M. and {Piron}, F. and {Pivato}, G. and {Racusin}, J.~L. and {Rain{\`o}}, S. and {Rando}, R. and {Razzano}, M. and {Razzaque}, S. and {Reimer}, A. and {Reimer}, O. and {Romoli}, C. and {Roth}, M. and {Ryde}, F. and {Sanchez}, D.~A. and {Sgr{\`o}}, C. and {Siskind}, E.~J. and {Sonbas}, E. and {Spinelli}, P. and {Stamatikos}, M. and {Takahashi}, H. and {Tanaka}, T. and {Thayer}, J.~G. and {Thayer}, J.~B. and {Tibaldo}, L. and {Tinivella}, M. and {Tosti}, G. and {Troja}, E. and {Usher}, T.~L. and {Vandenbroucke}, J. and {Vasileiou}, V. and {Vianello}, G. and {Vitale}, V. and {Waite}, A.~P. and {Winer}, B.~L. and {Wood}, K.~S. and {Yang}, Z. and {Gruber}, D. and {Bhat}, P.~N. and {Bissaldi}, E. and {Briggs}, M.~S. and {Burgess}, J.~M. and {Connaughton}, V. and {Foley}, S. and {Kippen}, R.~M. and {Kouveliotou}, C. and {McBreen}, S. and {McGlynn}, S. and {Paciesas}, W.~S. and {Pelassa}, V. and {Preece}, R. and {Rau}, A. and {van der Horst}, A.~J. and {von Kienlin}, A. and {Kann}, D.~A. and {Filgas}, R. and {Klose}, S. and {Kr{\"u}hler}, T. and {Fukui}, A. and {Sako}, T. and {Tristram}, P.~J. and {Oates}, S.~R. and {Ukwatta}, T.~N. and {Littlejohns}, O.},
        title = "{Multiwavelength Observations of GRB 110731A: GeV Emission from Onset to Afterglow}",
      journal = {\apj},
         year = 2013,
        month = feb,
       volume = {763},
       number = {2},
          eid = {71},
        pages = {71},
          doi = {10.1088/0004-637X/763/2/71},
archivePrefix = {arXiv},
       eprint = {1212.0973},
 primaryClass = {astro-ph.HE},
       adsurl = {https://ui.adsabs.harvard.edu/abs/2013ApJ...763...71A}
}

@ARTICLE{2016ApJ...818..190F,
   author = {{Fraija}, N. and {Lee}, W. and {Veres}, P.},
    title = "{Modeling the Early Multiwavelength Emission in GRB130427A}",
  journal = {\apj},
archivePrefix = "arXiv",
   eprint = {1601.01264},
 primaryClass = "astro-ph.HE",
     year = 2016,
    month = feb,
   volume = 818,
      eid = {190},
    pages = {190},
      doi = {10.3847/0004-637X/818/2/190},
   adsurl = {http://adsabs.harvard.edu/abs/2016ApJ...818..190F}
}

@ARTICLE{2009MNRAS.400L..75K,
   author = {{Kumar}, P. and {Barniol Duran}, R.},
    title = "{On the generation of high-energy photons detected by the Fermi Satellite from gamma-ray bursts}",
  journal = {\mnras},
archivePrefix = "arXiv",
   eprint = {0905.2417},
 primaryClass = "astro-ph.HE",
     year = 2009,
    month = nov,
   volume = 400,
    pages = {L75-L79},
      doi = {10.1111/j.1745-3933.2009.00766.x},
   adsurl = {http://adsabs.harvard.edu/abs/2009MNRAS.400L..75K}
}

@ARTICLE{2010MNRAS.409..226K,
   author = {{Kumar}, P. and {Barniol Duran}, R.},
    title = "{External forward shock origin of high-energy emission for three gamma-ray bursts detected by Fermi}",
  journal = {\mnras},
archivePrefix = "arXiv",
   eprint = {0910.5726},
 primaryClass = "astro-ph.HE",
     year = 2010,
    month = nov,
   volume = 409,
    pages = {226-236},
      doi = {10.1111/j.1365-2966.2010.17274.x},
   adsurl = {http://adsabs.harvard.edu/abs/2010MNRAS.409..226K}
}

@ARTICLE{2011ApJ...726...90Z,
   author = {{Zhang}, B. and {Yan}, H.},
    title = "{The Internal-collision-induced Magnetic Reconnection and Turbulence (ICMART) Model of Gamma-ray Bursts}",
  journal = {\apj},
archivePrefix = "arXiv",
   eprint = {1011.1197},
 primaryClass = "astro-ph.HE",
     year = 2011,
    month = jan,
   volume = 726,
      eid = {90},
    pages = {90},
      doi = {10.1088/0004-637X/726/2/90},
   adsurl = {http://adsabs.harvard.edu/abs/2011ApJ...726...90Z}
}

@ARTICLE{2006ApJ...653..454P,
   author = {{Pe'er}, A. and {Zhang}, B.},
    title = "{Synchrotron Emission in Small-Scale Magnetic Fields as a Possible Explanation for Prompt Emission Spectra of Gamma-Ray Bursts}",
  journal = {\apj},
   eprint = {astro-ph/0605641},
     year = 2006,
    month = dec,
   volume = 653,
    pages = {454-461},
      doi = {10.1086/508681},
   adsurl = {http://adsabs.harvard.edu/abs/2006ApJ...653..454P}
}

@ARTICLE{1992ApJ...395L..83N,
   author = {{Narayan}, R. and {Paczynski}, B. and {Piran}, T.},
    title = "{Gamma-ray bursts as the death throes of massive binary stars}",
  journal = {\apjl},
   eprint = {astro-ph/9204001},
     year = 1992,
    month = aug,
   volume = 395,
    pages = {L83-L86},
      doi = {10.1086/186493},
   adsurl = {http://adsabs.harvard.edu/abs/1992ApJ...395L..83N}
}

@ARTICLE{1998Natur.395..670G,
   author = {{Galama}, T.~J. and {Vreeswijk}, P.~M. and {van Paradijs}, J. and 
	{Kouveliotou}, C. and {Augusteijn}, T. and {B{\"o}hnhardt}, H. and 
	{Brewer}, J.~P. and {Doublier}, V. and {Gonzalez}, J.-F. and 
	{Leibundgut}, B. and {Lidman}, C. and {Hainaut}, O.~R. and {Patat}, F. and 
	{Heise}, J. and {in't Zand}, J. and {Hurley}, K. and {Groot}, P.~J. and 
	{Strom}, R.~G. and {Mazzali}, P.~A. and {Iwamoto}, K. and {Nomoto}, K. and 
	{Umeda}, H. and {Nakamura}, T. and {Young}, T.~R. and {Suzuki}, T. and 
	{Shigeyama}, T. and {Koshut}, T. and {Kippen}, M. and {Robinson}, C. and 
	{de Wildt}, P. and {Wijers}, R.~A.~M.~J. and {Tanvir}, N. and 
	{Greiner}, J. and {Pian}, E. and {Palazzi}, E. and {Frontera}, F. and 
	{Masetti}, N. and {Nicastro}, L. and {Feroci}, M. and {Costa}, E. and 
	{Piro}, L. and {Peterson}, B.~A. and {Tinney}, C. and {Boyle}, B. and 
	{Cannon}, R. and {Stathakis}, R. and {Sadler}, E. and {Begam}, M.~C. and 
	{Ianna}, P.},
    title = "{An unusual supernova in the error box of the {$\gamma$}-ray burst of 25 April 1998}",
  journal = {\nat},
   eprint = {astro-ph/9806175},
     year = 1998,
    month = oct,
   volume = 395,
    pages = {670-672},
      doi = {10.1038/27150},
   adsurl = {http://adsabs.harvard.edu/abs/1998Natur.395..670G}
}

@ARTICLE{2007NJPh....9...17L,
   author = {{Lee}, W.~H. and {Ramirez-Ruiz}, E.},
    title = "{The progenitors of short gamma-ray bursts}",
  journal = {New Journal of Physics},
   eprint = {astro-ph/0701874},
     year = 2007,
    month = jan,
   volume = 9,
    pages = {17},
      doi = {10.1088/1367-2630/9/1/017},
   adsurl = {http://adsabs.harvard.edu/abs/2007NJPh....9...17L}
}

@ARTICLE{2013Natur.500..547T,
   author = {{Tanvir}, N.~R. and {Levan}, A.~J. and {Fruchter}, A.~S. and 
	{Hjorth}, J. and {Hounsell}, R.~A. and {Wiersema}, K. and {Tunnicliffe}, R.~L.
	},
    title = "{A `kilonova' associated with the short-duration {$\gamma$}-ray burst GRB 130603B}",
  journal = {\nat},
archivePrefix = "arXiv",
   eprint = {1306.4971},
 primaryClass = "astro-ph.HE",
     year = 2013,
    month = aug,
   volume = 500,
    pages = {547-549},
      doi = {10.1038/nature12505},
   adsurl = {http://adsabs.harvard.edu/abs/2013Natur.500..547T}
}

@ARTICLE{2017ApJ...848L..13A,
   author = {{Abbott}, B.~P. and {Abbott}, R. and {Abbott}, T.~D. and {Acernese}, F. and 
	{Ackley}, K. and {Adams}, C. and {Adams}, T. and {Addesso}, P. and 
	{Adhikari}, R.~X. and {Adya}, V.~B. and et al.},
    title = "{Gravitational Waves and Gamma-Rays from a Binary Neutron Star Merger: GW170817 and GRB 170817A}",
  journal = {\apjl},
archivePrefix = "arXiv",
   eprint = {1710.05834},
 primaryClass = "astro-ph.HE",
     year = 2017,
    month = oct,
   volume = 848,
      eid = {L13},
    pages = {L13},
      doi = {10.3847/2041-8213/aa920c},
   adsurl = {http://adsabs.harvard.edu/abs/2017ApJ...848L..13A}
}

@ARTICLE{2015PhR...561....1K,
   author = {{Kumar}, P. and {Zhang}, B.},
    title = "{The physics of gamma-ray bursts {\amp} relativistic jets}",
  journal = {\physrep},
archivePrefix = "arXiv",
   eprint = {1410.0679},
 primaryClass = "astro-ph.HE",
     year = 2015,
    month = feb,
   volume = 561,
    pages = {1-109},
      doi = {10.1016/j.physrep.2014.09.008},
   adsurl = {http://adsabs.harvard.edu/abs/2015PhR...561....1K}
}

@ARTICLE{1999ApJ...513..669K,
   author = {{Kobayashi}, S. and {Piran}, T. and {Sari}, R.},
    title = "{Hydrodynamics of a Relativistic Fireball: The Complete Evolution}",
  journal = {\apj},
   eprint = {astro-ph/9803217},
     year = 1999,
    month = mar,
   volume = 513,
    pages = {669-678},
      doi = {10.1086/306868},
   adsurl = {http://adsabs.harvard.edu/abs/1999ApJ...513..669K}
}

@ARTICLE{1994MNRAS.270..480T,
   author = {{Thompson}, C.},
    title = "{A Model of Gamma-Ray Bursts}",
  journal = {\mnras},
     year = 1994,
    month = oct,
   volume = 270,
    pages = {480},
      doi = {10.1093/mnras/270.3.480},
   adsurl = {http://ukads.nottingham.ac.uk/abs/1994MNRAS.270..480T}
}

@ARTICLE{2019ApJ...883..162F,
       author = {{Fraija}, N. and {Barniol Duran}, R. and {Dichiara}, S. and
         {Beniamini}, P.},
        title = "{Synchrotron Self-Compton as a Likely Mechanism of Photons beyond the Synchrotron Limit in GRB 190114C}",
      journal = {\apj},
         year = 2019,
        month = oct,
       volume = {883},
       number = {2},
          eid = {162},
        pages = {162},
          doi = {10.3847/1538-4357/ab3ec4},
archivePrefix = {arXiv},
       eprint = {1907.06675},
 primaryClass = {astro-ph.HE},
       adsurl = {https://ui.adsabs.harvard.edu/abs/2019ApJ...883..162F}
}

@ARTICLE{1993ApJ...405..273W,
       author = {{Woosley}, S.~E.},
        title = "{Gamma-Ray Bursts from Stellar Mass Accretion Disks around Black Holes}",
      journal = {\apj},
         year = "1993",
        month = "Mar",
       volume = {405},
        pages = {273},
          doi = {10.1086/172359},
       adsurl = {https://ui.adsabs.harvard.edu/abs/1993ApJ...405..273W}
}

@BOOK{1972gcpa.book.....W,
       author = {{Weinberg}, Steven},
        title = "{Gravitation and Cosmology}",
         year = 1972,
    pulisher  = {Wiley},
       adsurl = {https://ui.adsabs.harvard.edu/abs/1972gcpa.book.....W}
}

@ARTICLE{2020A&A...641A...6P,
       author = {{Planck Collaboration} and {Aghanim}, N. and {Akrami}, Y. and {Ashdown}, M. and {Aumont}, J. and {Baccigalupi}, C. and {et al.}},
        title = "{Planck 2018 results. VI. Cosmological parameters}",
      journal = {\aap},
         year = 2020,
        month = sep,
       volume = {641},
          eid = {A6},
        pages = {A6},
          doi = {10.1051/0004-6361/201833910},
archivePrefix = {arXiv},
       eprint = {1807.06209},
 primaryClass = {astro-ph.CO},
       adsurl = {https://ui.adsabs.harvard.edu/abs/2020A&A...641A...6P}
}

@ARTICLE{1999Natur.401..453B,
       author = {{Bloom}, J.~S. and {Kulkarni}, S.~R. and {Djorgovski}, S.~G. and
         {Eichelberger}, A.~C. and {C{\^o}t{\'e}}, P. and {et al.}},
        title = "{The unusual afterglow of the {\ensuremath{\gamma}}-ray burst of 26 March 1998 as evidence for a supernova connection}",
      journal = {\nat},
         year = "1999",
        month = "Sep",
       volume = {401},
       number = {6752},
        pages = {453-456},
          doi = {10.1038/46744},
archivePrefix = {arXiv},
       eprint = {astro-ph/9905301},
 primaryClass = {astro-ph},
       adsurl = {https://ui.adsabs.harvard.edu/abs/1999Natur.401..453B}
}

@ARTICLE{2001ApJ...550..410M,
       author = {{MacFadyen}, A.~I. and {Woosley}, S.~E. and {Heger}, A.},
        title = "{Supernovae, Jets, and Collapsars}",
      journal = {\apj},
         year = "2001",
        month = "Mar",
       volume = {550},
       number = {1},
        pages = {410-425},
          doi = {10.1086/319698},
archivePrefix = {arXiv},
       eprint = {astro-ph/9910034},
 primaryClass = {astro-ph},
       adsurl = {https://ui.adsabs.harvard.edu/abs/2001ApJ...550..410M}
}

@ARTICLE{1992ApJ...392L...9D,
       author = {{Duncan}, Robert C. and {Thompson}, Christopher},
        title = "{Formation of Very Strongly Magnetized Neutron Stars: Implications for Gamma-Ray Bursts}",
      journal = {\apjl},
         year = "1992",
        month = "Jun",
       volume = {392},
        pages = {L9},
          doi = {10.1086/186413},
       adsurl = {https://ui.adsabs.harvard.edu/abs/1992ApJ...392L...9D}
}

@ARTICLE{2011MNRAS.413.2031M,
       author = {{Metzger}, B.~D. and {Giannios}, D. and {Thompson}, T.~A. and
         {Bucciantini}, N. and {Quataert}, E.},
        title = "{The protomagnetar model for gamma-ray bursts}",
      journal = {\mnras},
         year = "2011",
        month = "May",
       volume = {413},
       number = {3},
        pages = {2031-2056},
          doi = {10.1111/j.1365-2966.2011.18280.x},
archivePrefix = {arXiv},
       eprint = {1012.0001},
 primaryClass = {astro-ph.HE},
       adsurl = {https://ui.adsabs.harvard.edu/abs/2011MNRAS.413.2031M}
}

@ARTICLE{Kouveliotou1993,
       author = {{Kouveliotou}, Chryssa and {Meegan}, Charles A. and
         {Fishman}, Gerald J. and {Bhat}, Narayana P. and {Briggs}, Michael S. and
         {Koshut}, Thomas M. and {Paciesas}, William S. and
         {Pendleton}, Geoffrey N.},
        title = "{Identification of Two Classes of Gamma-Ray Bursts}",
      journal = {\apjl},
         year = 1993,
        month = aug,
       volume = {413},
        pages = {L101},
          doi = {10.1086/186969},
       adsurl = {https://ui.adsabs.harvard.edu/abs/1993ApJ...413L.101K}
}

@ARTICLE{2007MNRAS.376L..48R,
       author = {{Rosswog}, Stephan},
        title = "{Fallback accretion in the aftermath of a compact binary merger}",
      journal = {\mnras},
         year = 2007,
        month = mar,
       volume = {376},
       number = {1},
        pages = {L48-L51},
          doi = {10.1111/j.1745-3933.2007.00284.x},
archivePrefix = {arXiv},
       eprint = {astro-ph/0611440},
 primaryClass = {astro-ph},
       adsurl = {https://ui.adsabs.harvard.edu/abs/2007MNRAS.376L..48R}
}

@ARTICLE{2013MNRAS.435..502F,
       author = {{Fern{\'a}ndez}, Rodrigo and {Metzger}, Brian D.},
        title = "{Delayed outflows from black hole accretion tori following neutron star binary coalescence}",
      journal = {\mnras},
         year = 2013,
        month = oct,
       volume = {435},
       number = {1},
        pages = {502-517},
          doi = {10.1093/mnras/stt1312},
archivePrefix = {arXiv},
       eprint = {1304.6720},
 primaryClass = {astro-ph.HE},
       adsurl = {https://ui.adsabs.harvard.edu/abs/2013MNRAS.435..502F}
}

@ARTICLE{2001ApJ...552L..35Z,
       author = {{Zhang}, Bing and {M{\'e}sz{\'a}ros}, Peter},
        title = "{Gamma-Ray Burst Afterglow with Continuous Energy Injection: Signature of a Highly Magnetized Millisecond Pulsar}",
      journal = {\apjl},
         year = "2001",
        month = "May",
       volume = {552},
       number = {1},
        pages = {L35-L38},
          doi = {10.1086/320255},
archivePrefix = {arXiv},
       eprint = {astro-ph/0011133},
 primaryClass = {astro-ph},
       adsurl = {https://ui.adsabs.harvard.edu/abs/2001ApJ...552L..35Z}
}

@ARTICLE{2010ApJ...725.2209L,
       author = {{Liang}, En-Wei and {Yi}, Shuang-Xi and {Zhang}, Jin and
         {L{\"u}}, Hou-Jun and {Zhang}, Bin-Bin and {Zhang}, Bing},
        title = "{Constraining Gamma-ray Burst Initial Lorentz Factor with the Afterglow Onset Feature and Discovery of a Tight {\ensuremath{\Gamma}}$_{0}$-E $_{{\ensuremath{\gamma}},iso}$ Correlation}",
      journal = {\apj},
         year = "2010",
        month = "Dec",
       volume = {725},
       number = {2},
        pages = {2209-2224},
          doi = {10.1088/0004-637X/725/2/2209},
archivePrefix = {arXiv},
       eprint = {0912.4800},
 primaryClass = {astro-ph.HE},
       adsurl = {https://ui.adsabs.harvard.edu/abs/2010ApJ...725.2209L}
}

@ARTICLE{2012MNRAS.420..483G,
       author = {{Ghirlanda}, G. and {Nava}, L. and {Ghisellini}, G. and {Celotti}, A. and
         {Burlon}, D. and {Covino}, S. and {Melandri}, A.},
        title = "{Gamma-ray bursts in the comoving frame}",
      journal = {\mnras},
         year = "2012",
        month = "Feb",
       volume = {420},
       number = {1},
        pages = {483-494},
          doi = {10.1111/j.1365-2966.2011.20053.x},
archivePrefix = {arXiv},
       eprint = {1107.4096},
 primaryClass = {astro-ph.HE},
       adsurl = {https://ui.adsabs.harvard.edu/abs/2012MNRAS.420..483G}
}

@ARTICLE{2018ApJ...857...95M,
       author = {{Metzger}, Brian D. and {Beniamini}, Paz and {Giannios}, Dimitrios},
        title = "{Effects of Fallback Accretion on Protomagnetar Outflows in Gamma-Ray Bursts and Superluminous Supernovae}",
      journal = {\apj},
         year = "2018",
        month = "Apr",
       volume = {857},
       number = {2},
          eid = {95},
        pages = {95},
          doi = {10.3847/1538-4357/aab70c},
archivePrefix = {arXiv},
       eprint = {1802.07750},
 primaryClass = {astro-ph.HE},
       adsurl = {https://ui.adsabs.harvard.edu/abs/2018ApJ...857...95M}
}

@ARTICLE{2011ApJ...736..108P,
       author = {{Piro}, Anthony L. and {Ott}, Christian D.},
        title = "{Supernova Fallback onto Magnetars and Propeller-powered Supernovae}",
      journal = {\apj},
         year = 2011,
        month = aug,
       volume = {736},
       number = {2},
          eid = {108},
        pages = {108},
          doi = {10.1088/0004-637X/736/2/108},
archivePrefix = {arXiv},
       eprint = {1104.0252},
 primaryClass = {astro-ph.HE},
       adsurl = {https://ui.adsabs.harvard.edu/abs/2011ApJ...736..108P}
}

@ARTICLE{2009MNRAS.396.2038B,
       author = {{Bucciantini}, N. and {Quataert}, E. and {Metzger}, B.~D. and
         {Thompson}, T.~A. and {Arons}, J. and {Del Zanna}, L.},
        title = "{Magnetized relativistic jets and long-duration GRBs from magnetar spin-down during core-collapse supernovae}",
      journal = {\mnras},
         year = "2009",
        month = "Jul",
       volume = {396},
       number = {4},
        pages = {2038-2050},
          doi = {10.1111/j.1365-2966.2009.14940.x},
archivePrefix = {arXiv},
       eprint = {0901.3801},
 primaryClass = {astro-ph.HE},
       adsurl = {https://ui.adsabs.harvard.edu/abs/2009MNRAS.396.2038B}
}

@ARTICLE{2019arXiv191109862Z,
       author = {{Zhang}, Bing},
        title = "{Astrophysics: Extreme emission seen from $\gamma$-ray bursts}",
      journal = {arXiv e-prints},
         year = "2019",
        month = "Nov",
          eid = {arXiv:1911.09862},
        pages = {arXiv:1911.09862},
archivePrefix = {arXiv},
       eprint = {1911.09862},
 primaryClass = {astro-ph.HE},
       adsurl = {https://ui.adsabs.harvard.edu/abs/2019arXiv191109862Z}
}

@ARTICLE{2021ApJ...918...12F,
       author = {{Fraija}, N. and {Veres}, P. and {Beniamini}, P. and {Galvan-Gamez}, A. and {Metzger}, B.~D. and {Barniol Duran}, R. and {Becerra}, R.~L.},
        title = "{On the Origin of the Multi-GeV Photons from the Closest Burst with Intermediate Luminosity: GRB 190829A}",
      journal = {\apj},
         year = 2021,
        month = sep,
       volume = {918},
       number = {1},
          eid = {12},
        pages = {12},
          doi = {10.3847/1538-4357/ac0aed},
archivePrefix = {arXiv},
       eprint = {2003.11252},
 primaryClass = {astro-ph.HE},
       adsurl = {https://ui.adsabs.harvard.edu/abs/2021ApJ...918...12F}
}

@article{lu14,
	title        = {A test of the millisecond magnetar central engine model of gamma-ray bursts with swift data},
	author       = {L{\"u}, Hou-Jun and Zhang, Bing},
	year         = 2014,
	journal      = {The Astrophysical Journal},
	publisher    = {IOP Publishing},
	volume       = 785,
	number       = 1,
	pages        = 74
}

@article{ber13,
	title        = {How to switch a gamma-ray burst on and off through a magnetar},
	author       = {Bernardini, MG and Campana, S and Ghisellini, G and d'Avanzo, P and Burlon, D and Covino, S and Ghirlanda, G and Melandri, A and Salvaterra, R and Vergani, SD and others},
	year         = 2013,
	journal      = {The Astrophysical Journal},
	publisher    = {IOP Publishing},
	volume       = 775,
	number       = 1,
	pages        = 67
}

@article{li18,
	title        = {Constraining the Type of Central Engine of GRBs with Swift Data},
	author       = {Li, Liang and Wu, Xue-Feng and Lei, Wei-Hua and Dai, Zi-Gao and Liang, En-Wei and Ryde, Felix},
	year         = 2018,
	journal      = {The Astrophysical Journal Supplement Series},
	publisher    = {IOP Publishing},
	volume       = 236,
	number       = 2,
	pages        = 26
}

@ARTICLE{Troja2007,
       author = {{Troja}, E. and {Cusumano}, G. and {O'Brien}, P.~T. and {Zhang}, B. and {Sbarufatti}, B. and {Mangano}, V. and {Willingale}, R. and {Chincarini}, G. and {Osborne}, J.~P. and {Marshall}, F.~E. and {Burrows}, D.~N. and {Campana}, S. and {Gehrels}, N. and {Guidorzi}, C. and {Krimm}, H.~A. and {La Parola}, V. and {Liang}, E.~W. and {Mineo}, T. and {Moretti}, A. and {Page}, K.~L. and {Romano}, P. and {Tagliaferri}, G. and {Zhang}, B.~B. and {Page}, M.~J. and {Schady}, P.},
        title = "{Swift Observations of GRB 070110: An Extraordinary X-Ray Afterglow Powered by the Central Engine}",
      journal = {apj},
         year = 2007,
        month = aug,
       volume = {665},
       number = {1},
        pages = {599-607},
          doi = {10.1086/519450},
archivePrefix = {arXiv},
       eprint = {astro-ph/0702220},
 primaryClass = {astro-ph},
       adsurl = {https://ui.adsabs.harvard.edu/abs/2007ApJ...665..599T}
}

@ARTICLE{Lyons2010,
       author = {{Lyons}, N. and {O'Brien}, P.~T. and {Zhang}, B. and {Willingale}, R. and {Troja}, E. and {Starling}, R.~L.~C.},
        title = "{Can X-ray emission powered by a spinning-down magnetar explain some gamma-ray burst light-curve features?}",
      journal = {mnras},
         year = 2010,
        month = feb,
       volume = {402},
       number = {2},
        pages = {705-712},
          doi = {10.1111/j.1365-2966.2009.15538.x},
archivePrefix = {arXiv},
       eprint = {0908.3798},
 primaryClass = {astro-ph.HE},
       adsurl = {https://ui.adsabs.harvard.edu/abs/2010MNRAS.402..705L}
}

@ARTICLE{Rowlinson2010,
       author = {{Rowlinson}, A. and {O'Brien}, P.~T. and {Tanvir}, N.~R. and {Zhang}, B. and {Evans}, P.~A. and {Lyons}, N. and {Levan}, A.~J. and {Willingale}, R. and {Page}, K.~L. and {Onal}, O. and {Burrows}, D.~N. and {Beardmore}, A.~P. and {Ukwatta}, T.~N. and {Berger}, E. and {Hjorth}, J. and {Fruchter}, A.~S. and {Tunnicliffe}, R.~L. and {Fox}, D.~B. and {Cucchiara}, A.},
        title = "{The unusual X-ray emission of the short Swift GRB 090515: evidence for the formation of a magnetar?}",
      journal = {mnras},
         year = 2010,
        month = dec,
       volume = {409},
       number = {2},
        pages = {531-540},
          doi = {10.1111/j.1365-2966.2010.17354.x},
archivePrefix = {arXiv},
       eprint = {1007.2185},
 primaryClass = {astro-ph.HE},
       adsurl = {https://ui.adsabs.harvard.edu/abs/2010MNRAS.409..531R}
}

@ARTICLE{Rowlinson2013,
       author = {{Rowlinson}, A. and {O'Brien}, P.~T. and {Metzger}, B.~D. and {Tanvir}, N.~R. and {Levan}, A.~J.},
        title = "{Signatures of magnetar central engines in short GRB light curves}",
      journal = {mnras},
         year = 2013,
        month = apr,
       volume = {430},
       number = {2},
        pages = {1061-1087},
          doi = {10.1093/mnras/sts683},
archivePrefix = {arXiv},
       eprint = {1301.0629},
 primaryClass = {astro-ph.HE},
       adsurl = {https://ui.adsabs.harvard.edu/abs/2013MNRAS.430.1061R}
}

@ARTICLE{Rowlinson2014,
       author = {{Rowlinson}, A. and {Gompertz}, B.~P. and {Dainotti}, M. and
         {O'Brien}, P.~T. and {Wijers}, R.~A.~M.~J. and {van der Horst}, A.~J.},
        title = "{Constraining properties of GRB magnetar central engines using the observed plateau luminosity and duration correlation}",
      journal = {Monthly Notices of the Royal Astronomical Society},
         year = 2014,
        month = sep,
       volume = {443},
       number = {2},
        pages = {1779-1787},
          doi = {10.1093/mnras/stu1277},
archivePrefix = {arXiv},
       eprint = {1407.1053},
 primaryClass = {astro-ph.HE},
       adsurl = {https://ui.adsabs.harvard.edu/abs/2014MNRAS.443.1779R}
}

@ARTICLE{stratta2018,
       author = {{Stratta}, Giulia and {Dainotti}, Maria Giovanna and {Dall'Osso}, Simone and {Hernandez}, X. and {De Cesare}, Giovanni},
        title = "{On the Magnetar Origin of the GRBs Presenting X-Ray Afterglow Plateaus}",
      journal = {apj},
         year = 2018,
        month = dec,
       volume = {869},
       number = {2},
          eid = {155},
        pages = {155},
          doi = {10.3847/1538-4357/aadd8f},
archivePrefix = {arXiv},
       eprint = {1804.08652},
 primaryClass = {astro-ph.HE},
       adsurl = {https://ui.adsabs.harvard.edu/abs/2018ApJ...869..155S}
}

@ARTICLE{Rea2015,
       author = {{Rea}, N. and {Gull{\'o}n}, M. and {Pons}, J.~A. and {Perna}, R. and {Dainotti}, M.~G. and {Miralles}, J.~A. and {Torres}, D.~F.},
        title = "{Constraining the GRB-Magnetar Model by Means of the Galactic Pulsar Population}",
      journal = {apj},
         year = 2015,
        month = nov,
       volume = {813},
       number = {2},
          eid = {92},
        pages = {92},
          doi = {10.1088/0004-637X/813/2/92},
archivePrefix = {arXiv},
       eprint = {1510.01430},
 primaryClass = {astro-ph.HE},
       adsurl = {https://ui.adsabs.harvard.edu/abs/2015ApJ...813...92R}
}

@ARTICLE{Zou2022,
       author = {{Zou}, Le and {Liang}, En-Wei},
        title = "{Early evolution of a newborn magnetar with strong precession motion in GRB 180620A}",
      journal = {\mnras},
         year = 2022,
        month = jun,
       volume = {513},
       number = {1},
        pages = {L89-L93},
          doi = {10.1093/mnrasl/slac040},
archivePrefix = {arXiv},
       eprint = {2204.03210},
 primaryClass = {astro-ph.HE},
       adsurl = {https://ui.adsabs.harvard.edu/abs/2022MNRAS.513L..89Z}
}

@ARTICLE{Becerra2019,
       author = {{Becerra}, R.~L. and {De Colle}, F. and {Watson}, A.~M. and {Fraija}, N. and {Butler}, N.~R. and {Lee}, W.~H. and {Rom{\'a}n-Z{\'u}{\~n}iga}, C.~G. and {Bloom}, J.~S. and {Gonz{\'a}lez}, J.~J. and {Kutyrev}, A.~S. and {Prochaska}, J.~X. and {Ramirez-Ruiz}, E. and {Richer}, M.~G. and {Troja}, E.},
        title = "{GRB 180620A: Evidence for Late-time Energy Injection}",
      journal = {\apj},
         year = 2019,
        month = dec,
       volume = {887},
       number = {2},
          eid = {254},
        pages = {254},
          doi = {10.3847/1538-4357/ab5859},
archivePrefix = {arXiv},
       eprint = {1910.09743},
 primaryClass = {astro-ph.HE},
       adsurl = {https://ui.adsabs.harvard.edu/abs/2019ApJ...887..254B}
}

@ARTICLE{Lu2015,
       author = {{L{\"u}}, Hou-Jun and {Zhang}, Bing and {Lei}, Wei-Hua and {Li}, Ye and {Lasky}, Paul D.},
        title = "{The Millisecond Magnetar Central Engine in Short GRBs}",
      journal = {apj},
         year = 2015,
        month = jun,
       volume = {805},
       number = {2},
          eid = {89},
        pages = {89},
          doi = {10.1088/0004-637X/805/2/89},
archivePrefix = {arXiv},
       eprint = {1501.02589},
 primaryClass = {astro-ph.HE},
       adsurl = {https://ui.adsabs.harvard.edu/abs/2015ApJ...805...89L}
}

@ARTICLE{2017MNRAS.470.4925G,
       author = {{Gibson}, S.~L. and {Wynn}, G.~A. and {Gompertz}, B.~P. and {O'Brien}, P.~T.},
        title = "{Fallback accretion on to a newborn magnetar: short GRBs with extended emission}",
      journal = {\mnras},
         year = 2017,
        month = oct,
       volume = {470},
       number = {4},
        pages = {4925-4940},
          doi = {10.1093/mnras/stx1531},
archivePrefix = {arXiv},
       eprint = {1706.04802},
 primaryClass = {astro-ph.HE},
       adsurl = {https://ui.adsabs.harvard.edu/abs/2017MNRAS.470.4925G}
}

@ARTICLE{2000ApJ...528L..29B,
       author = {{Baumgarte}, Thomas W. and {Shapiro}, Stuart L. and {Shibata}, Masaru},
        title = "{On the Maximum Mass of Differentially Rotating Neutron Stars}",
      journal = {\apjl},
         year = 2000,
        month = jan,
       volume = {528},
       number = {1},
        pages = {L29-L32},
          doi = {10.1086/312425},
archivePrefix = {arXiv},
       eprint = {astro-ph/9910565},
 primaryClass = {astro-ph},
       adsurl = {https://ui.adsabs.harvard.edu/abs/2000ApJ...528L..29B}
}

@ARTICLE{2006PhRvD..73f4027S,
       author = {{Shibata}, Masaru and {Taniguchi}, Keisuke},
        title = "{Merger of binary neutron stars to a black hole: Disk mass, short gamma-ray bursts, and quasinormal mode ringing}",
      journal = {\prd},
         year = 2006,
        month = mar,
       volume = {73},
       number = {6},
          eid = {064027},
        pages = {064027},
          doi = {10.1103/PhysRevD.73.064027},
archivePrefix = {arXiv},
       eprint = {astro-ph/0603145},
 primaryClass = {astro-ph},
       adsurl = {https://ui.adsabs.harvard.edu/abs/2006PhRvD..73f4027S}
}

@ARTICLE{2011ApJ...732L...6R,
       author = {{Rezzolla}, Luciano and {Giacomazzo}, Bruno and {Baiotti}, Luca and {Granot}, Jonathan and {Kouveliotou}, Chryssa and {Aloy}, Miguel A.},
        title = "{The Missing Link: Merging Neutron Stars Naturally Produce Jet-like Structures and Can Power Short Gamma-ray Bursts}",
      journal = {\apjl},
         year = 2011,
        month = may,
       volume = {732},
       number = {1},
          eid = {L6},
        pages = {L6},
          doi = {10.1088/2041-8205/732/1/L6},
archivePrefix = {arXiv},
       eprint = {1101.4298},
 primaryClass = {astro-ph.HE},
       adsurl = {https://ui.adsabs.harvard.edu/abs/2011ApJ...732L...6R}
}

@ARTICLE{2025ApJ...994...17D,
       author = {{Dalessi}, S. and {Veres}, P. and {Hui}, C.~M. and {Bala}, S. and {Lesage}, S. and {Briggs}, M.~S. and {Goldstein}, A. and {Burns}, E. and {Wilson-Hodge}, C.~A. and {Fletcher}, C. and {Roberts}, O.~J. and {Bhat}, P.~N. and {Bissaldi}, E. and {Cleveland}, W.~H. and {Giles}, M.~M. and {Godwin}, M. and {Hamburg}, R. and {Hristov}, B.~A. and {Kocevski}, D. and {Mailyan}, B. and {Malacaria}, C. and {Mukherjee}, O. and {Scotton}, L. and {von Kienlin}, A. and {Wood}, J.},
        title = "{Fermi-GBM Observations of GRB 230307A: An Exceptionally Bright Long-duration Gamma-ray Burst with an Associated Kilonova}",
      journal = {\apj},
         year = 2025,
        month = nov,
       volume = {994},
       number = {1},
          eid = {17},
        pages = {17},
          doi = {10.3847/1538-4357/ae0a1d},
archivePrefix = {arXiv},
       eprint = {2507.12637},
 primaryClass = {astro-ph.HE},
       adsurl = {https://ui.adsabs.harvard.edu/abs/2025ApJ...994...17D}
}

@ARTICLE{2025NSRev..12E.401S,
       author = {{Sun}, H. and {Wang}, C.-W. and {Yang}, J. and {Zhang}, B.-B. and {Xiong}, S.-L. and {Yin}, Y.-H.~I. and {Liu}, Y. and {Li}, Y. and {Xue}, W.-C. and {Yan}, Z. and {Zhang}, C. and {Tan}, W.-J. and {Pan}, H.-W. and {Liu}, J.-C. and {Cheng}, H.-Q. and {Zhang}, Y.-Q. and {Hu}, J.-W. and {Zheng}, C. and {An}, Z.-H. and {Cai}, C. and {Cai}, Z.-M. and {Hu}, L. and {Jin}, C. and {Li}, D.-Y. and {Li}, X.-Q. and {Liu}, H.-Y. and {Liu}, M. and {Peng}, W.-X. and {Song}, L.-M. and {Sun}, S.-L. and {Sun}, X.-J. and {Wang}, X.-L. and {Wen}, X.-Y. and {Xiao}, S. and {Yi}, S.-X. and {Zhang}, F. and {Zhang}, W.-D. and {Zhang}, X.-F. and {Zhang}, Y.-H. and {Zhao}, D.-H. and {Zheng}, S.-J. and {Ling}, Z.-X. and {Zhang}, S.-N. and {Yuan}, W. and {Zhang}, B.},
        title = "{Magnetar emergence in a peculiar gamma-ray burst from a compact star merger}",
      journal = {National Science Review},
         year = 2025,
        month = mar,
       volume = {12},
       number = {3},
          eid = {nwae401},
        pages = {nwae401},
          doi = {10.1093/nsr/nwae401},
archivePrefix = {arXiv},
       eprint = {2307.05689},
 primaryClass = {astro-ph.HE},
       adsurl = {https://ui.adsabs.harvard.edu/abs/2025NSRev..12E.401S}
}

@ARTICLE{2023GCN.33406....1X,
       author = {{Xiong}, Shaolin and {Wang}, Chenwei and {Huang}, Yue and {Gecam Team}},
        title = "{GRB 230307A: GECAM detection of an extremely bright burst}",
      journal = {GRB Coordinates Network},
         year = 2023,
        month = mar,
       volume = {33406},
        pages = {1},
       adsurl = {https://ui.adsabs.harvard.edu/abs/2023GCN.33406....1X}
}

@ARTICLE{2023GCN.33427....1S,
       author = {{Svinkin}, D. and {Frederiks}, D. and {Ulanov}, M. and {Tsvetkova}, A. and {Lysenko}, A. and {Ridnaia}, A. and {Cline}, T. and {Konus-Wind Team}},
        title = "{Konus-Wind detection of GRB 230307A}",
      journal = {GRB Coordinates Network},
         year = 2023,
        month = mar,
       volume = {33427},
        pages = {1},
       adsurl = {https://ui.adsabs.harvard.edu/abs/2023GCN.33427....1S}
}

@ARTICLE{2023GCN.33412....1C,
       author = {{Casentini}, C. and {Tavani}, M. and {Pittori}, C. and {Lucarelli}, F. and {Verrecchia}, F. and {Argan}, A. and {Cardillo}, M. and {Evangelista}, Y. and {Foffano}, L. and {Piano}, G. and {Addis}, A. and {Baroncelli}, L. and {Bulgarelli}, A. and {di Piano}, A. and {Fioretti}, V. and {Panebianco}, G. and {Parmiggiani}, N. and {Longo}, F. and {Romani}, M. and {Marisaldi}, M. and {Pilia}, M. and {Trois}, A. and {Donnarumma}, I. and {Menegoni}, E. and {Ursi}, A. and {Giuliani}, A. and {Tempesta}, P. and {Agile Team}},
        title = "{GRB 230307A: AGILE/MCAL detection}",
      journal = {GRB Coordinates Network},
         year = 2023,
        month = mar,
       volume = {33412},
        pages = {1},
       adsurl = {https://ui.adsabs.harvard.edu/abs/2023GCN.33412....1C}
}

@ARTICLE{2023GCN.33410....1X,
       author = {{Xiao}, H. and {Krucker}, S.},
        title = "{Solar Orbiter STIX observation of GRB 230307A.}",
      journal = {GRB Coordinates Network},
         year = 2023,
        month = jan,
       volume = {33410},
        pages = {1},
       adsurl = {https://ui.adsabs.harvard.edu/abs/2023GCN.33410....1X}
}

@ARTICLE{2023GCN.33485....1G,
       author = {{Gillanders}, J. and {O'Connor}, B. and {Dichiara}, S. and {Troja}, E.},
        title = "{GRB 230307A: Continued Gemini-South observations confirm rapid optical fading}",
      journal = {GRB Coordinates Network},
         year = 2023,
        month = mar,
       volume = {33485},
        pages = {1},
       adsurl = {https://ui.adsabs.harvard.edu/abs/2023GCN.33485....1G}
}

@ARTICLE{2023GCN.33419....1E,
       author = {{Evans}, P.~A. and {Swift Team}},
        title = "{GRB 230307A: Tiled Swift observations}",
      journal = {GRB Coordinates Network},
         year = 2023,
        month = mar,
       volume = {33419},
        pages = {1},
       adsurl = {https://ui.adsabs.harvard.edu/abs/2023GCN.33419....1E}
}

@ARTICLE{2023ApJ...954L..29D,
       author = {{Dichiara}, S. and {Tsang}, D. and {Troja}, E. and {Neill}, D. and {Norris}, J.~P. and {Yang}, Y.-H.},
        title = "{A Luminous Precursor in the Extremely Bright GRB 230307A}",
      journal = {\apjl},
         year = 2023,
        month = sep,
       volume = {954},
       number = {1},
          eid = {L29},
        pages = {L29},
          doi = {10.3847/2041-8213/acf21d},
archivePrefix = {arXiv},
       eprint = {2307.02996},
 primaryClass = {astro-ph.HE},
       adsurl = {https://ui.adsabs.harvard.edu/abs/2023ApJ...954L..29D}
}

@ARTICLE{2024MNRAS.529L..67D,
       author = {{Du}, Zhao-Wei and {L{\"u}}, HouJun and {Liu}, Xiaoxuan and {Liang}, EnWei},
        title = "{The jet composition of GRB 230307A: Poynting-flux-dominated outflow?}",
      journal = {\mnras},
         year = 2024,
        month = mar,
       volume = {529},
       number = {1},
        pages = {L67-L72},
          doi = {10.1093/mnrasl/slad203},
archivePrefix = {arXiv},
       eprint = {2401.05002},
 primaryClass = {astro-ph.HE},
       adsurl = {https://ui.adsabs.harvard.edu/abs/2024MNRAS.529L..67D}
}

@ARTICLE{2024Natur.626..737L,
       author = {{Levan}, Andrew J. and {Gompertz}, Benjamin P. and {Salafia}, Om Sharan and {Bulla}, Mattia and {Burns}, Eric and {Hotokezaka}, Kenta and {Izzo}, Luca and {Lamb}, Gavin P. and {Malesani}, Daniele B. and {Oates}, Samantha R. and {Ravasio}, Maria Edvige and {Rouco Escorial}, Alicia and {Schneider}, Benjamin and {Sarin}, Nikhil and {Schulze}, Steve and {Tanvir}, Nial R. and {Ackley}, Kendall and {Anderson}, Gemma and {Brammer}, Gabriel B. and {Christensen}, Lise and {Dhillon}, Vikram S. and {Evans}, Phil A. and {Fausnaugh}, Michael and {Fong}, Wen-fai and {Fruchter}, Andrew S. and {Fryer}, Chris and {Fynbo}, Johan P.~U. and {Gaspari}, Nicola and {Heintz}, Kasper E. and {Hjorth}, Jens and {Kennea}, Jamie A. and {Kennedy}, Mark R. and {Laskar}, Tanmoy and {Leloudas}, Giorgos and {Mandel}, Ilya and {Martin-Carrillo}, Antonio and {Metzger}, Brian D. and {Nicholl}, Matt and {Nugent}, Anya and {Palmerio}, Jesse T. and {Pugliese}, Giovanna and {Rastinejad}, Jillian and {Rhodes}, Lauren and {Rossi}, Andrea and {Saccardi}, Andrea and {Smartt}, Stephen J. and {Stevance}, Heloise F. and {Tohuvavohu}, Aaron and {van der Horst}, Alexander and {Vergani}, Susanna D. and {Watson}, Darach and {Barclay}, Thomas and {Bhirombhakdi}, Kornpob and {Breedt}, Elm{\'e} and {Breeveld}, Alice A. and {Brown}, Alexander J. and {Campana}, Sergio and {Chrimes}, Ashley A. and {D'Avanzo}, Paolo and {D'Elia}, Valerio and {De Pasquale}, Massimiliano and {Dyer}, Martin J. and {Galloway}, Duncan K. and {Garbutt}, James A. and {Green}, Matthew J. and {Hartmann}, Dieter H. and {Jakobsson}, P{\'a}ll and {Kerry}, Paul and {Kouveliotou}, Chryssa and {Langeroodi}, Danial and {Le Floc'h}, Emeric and {Leung}, James K. and {Littlefair}, Stuart P. and {Munday}, James and {O'Brien}, Paul and {Parsons}, Steven G. and {Pelisoli}, Ingrid and {Sahman}, David I. and {Salvaterra}, Ruben and {Sbarufatti}, Boris and {Steeghs}, Danny and {Tagliaferri}, Gianpiero and {Th{\"o}ne}, Christina C. and {de Ugarte Postigo}, Antonio and {Kann}, David Alexander},
        title = "{Heavy-element production in a compact object merger observed by JWST}",
      journal = {\nat},
         year = 2024,
        month = feb,
       volume = {626},
       number = {8000},
        pages = {737-741},
          doi = {10.1038/s41586-023-06759-1},
archivePrefix = {arXiv},
       eprint = {2307.02098},
 primaryClass = {astro-ph.HE},
       adsurl = {https://ui.adsabs.harvard.edu/abs/2024Natur.626..737L}
}

@ARTICLE{2024ApJ...964L...9W,
       author = {{Wang}, Xiangyu Ivy and {Yu}, Yun-Wei and {Ren}, Jia and {Yang}, Jun and {Zou}, Ze-Cheng and {Zhu}, Jin-Ping},
        title = "{What Powered the Kilonova-like Emission after GRB 230307A in the Framework of a Neutron Star─White Dwarf Merger?}",
      journal = {\apjl},
         year = 2024,
        month = mar,
       volume = {964},
       number = {1},
          eid = {L9},
        pages = {L9},
          doi = {10.3847/2041-8213/ad2df6},
archivePrefix = {arXiv},
       eprint = {2402.11304},
 primaryClass = {astro-ph.HE},
       adsurl = {https://ui.adsabs.harvard.edu/abs/2024ApJ...964L...9W}
}

@ARTICLE{2024ApJ...963L..26Z,
       author = {{Zhong}, Shu-Qing and {Li}, Long and {Xiao}, Di and {Sun}, Hui and {Zhang}, Bin-Bin and {Dai}, Zi-Gao},
        title = "{The Very Early Soft X-Ray Plateau of GRB 230307A: Signature of an Evolving Radiative Efficiency in Magnetar Wind Dissipation?}",
      journal = {\apjl},
         year = 2024,
        month = mar,
       volume = {963},
       number = {1},
          eid = {L26},
        pages = {L26},
          doi = {10.3847/2041-8213/ad2852},
archivePrefix = {arXiv},
       eprint = {2402.10619},
 primaryClass = {astro-ph.HE},
       adsurl = {https://ui.adsabs.harvard.edu/abs/2024ApJ...963L..26Z}
}

@ARTICLE{2024ApJ...962L..37D,
       author = {{Dai}, Cui-Yuan and {Guo}, Chen-Lei and {Zhang}, Hai-Ming and {Liu}, Ruo-Yu and {Wang}, Xiang-Yu},
        title = "{Evidence for a Compact Stellar Merger Origin for GRB 230307A From Fermi-LAT and Multiwavelength Afterglow Observations}",
      journal = {\apjl},
         year = 2024,
        month = feb,
       volume = {962},
       number = {2},
          eid = {L37},
        pages = {L37},
          doi = {10.3847/2041-8213/ad2680},
archivePrefix = {arXiv},
       eprint = {2312.01074},
 primaryClass = {astro-ph.HE},
       adsurl = {https://ui.adsabs.harvard.edu/abs/2024ApJ...962L..37D}
}

@ARTICLE{2025A&A...701A.172G,
       author = {{Gupta}, S. and {Gupta}, R. and {Chattopadhayay}, T. and {Sahayanathan}, S. and {Frederiks}, D. and {Svinkin}, D. and {Bhattacharya}, D. and {Racusin}, J. and {Vadawale}, S. and {Bhalerao}, V. and {Lysenko}, A. and {Ridnaia}, A. and {Tsvetkova}, A. and {Ulanov}, M.},
        title = "{Time-resolved spectro-polarimetric analysis of extremely bright GRB 230307A: Possible evidence of evolution from photospheric to synchrotron dominated emission}",
      journal = {\aap},
         year = 2025,
        month = sep,
       volume = {701},
          eid = {A172},
        pages = {A172},
          doi = {10.1051/0004-6361/202555055},
archivePrefix = {arXiv},
       eprint = {2504.05038},
 primaryClass = {astro-ph.HE},
       adsurl = {https://ui.adsabs.harvard.edu/abs/2025A&A...701A.172G}
}

@ARTICLE{2026MNRAS.549ag949F,
       author = {{Fraija}, Nissim},
        title = "{Long-duration GRB 211211A: internal energy dissipation driven by a long-lived magnetar}",
      journal = {\mnras},
         year = 2026,
        month = jun,
       volume = {549},
       number = {2},
          eid = {stag949},
        pages = {stag949},
          doi = {10.1093/mnras/stag949},
archivePrefix = {arXiv},
       eprint = {2605.30025},
 primaryClass = {astro-ph.HE},
       adsurl = {https://ui.adsabs.harvard.edu/abs/2026MNRAS.549ag949F}
}

@article{ParfreyTchekhovskoy2024,
  author  = {Parfrey, Kyle and Tchekhovskoy, Alexander},
  title   = {Accreting Neutron Stars in {3D} General-relativistic
             Magnetohydrodynamic Simulations: Jets, Magnetic
             Polarity, and the Interchange Slingshot},
  journal = {ApJ},
  year    = {2024},
  volume  = {975},
  number  = {1},
  pages   = {57},
  doi     = {10.3847/1538-4357/ad737b}
}

@article{Prasanna2026,
  author        = {Prasanna, Tejas and Parfrey, Kyle and
                   Metzger, Brian D. and Gottlieb, Ore and
                   Beloborodov, Andrei and Chatterjee, Koushik},
  title         = {{GRMHD} Simulations of Accreting Proto-Magnetars I.
                   Implications for Gamma-Ray Burst Jets
                   and Energetic Explosions},
  journal       = {arXiv e-prints},
  year          = {2026},
  pages         = {arXiv:2609.00174},
  eprint        = {2609.00174},
  archivePrefix = {arXiv},
  primaryClass  = {astro-ph.HE},
  doi           = {10.48550/arXiv.2609.00174}
}

@ARTICLE{2009ApJ...703..675N,
       author = {{Nakar}, Ehud and {Ando}, Shin'ichiro and {Sari}, Re'em},
        title = "{Klein-Nishina Effects on Optically Thin Synchrotron and Synchrotron Self-Compton Spectrum}",
      journal = {\apj},
         year = 2009,
        month = sep,
       volume = {703},
       number = {1},
        pages = {675-691},
          doi = {10.1088/0004-637X/703/1/675},
archivePrefix = {arXiv},
       eprint = {0903.2557},
 primaryClass = {astro-ph.HE},
       adsurl = {https://ui.adsabs.harvard.edu/abs/2009ApJ...703..675N}
}

@ARTICLE{2008MNRAS.384...33K,
       author = {{Kumar}, Pawan and {McMahon}, Erin},
        title = "{A general scheme for modelling {\ensuremath{\gamma}}-ray burst prompt emission}",
      journal = {\mnras},
         year = 2008,
        month = feb,
       volume = {384},
       number = {1},
        pages = {33-63},
          doi = {10.1111/j.1365-2966.2007.12621.x},
archivePrefix = {arXiv},
       eprint = {0802.2704},
 primaryClass = {astro-ph},
       adsurl = {https://ui.adsabs.harvard.edu/abs/2008MNRAS.384...33K}
}

@article{2022MNRAS.514.6011B,
  author = {Bhattacharya, Mukul and Horiuchi, Shunsaku and Murase, Kohta},
  title = {On the synthesis of heavy nuclei in protomagnetar outflows and implications for ultra-high energy cosmic rays},
  journal = {Monthly Notices of the Royal Astronomical Society},
  year = {2022},
  volume = {514},
  number = {4},
  pages = {6011--6024},
  doi = {10.1093/mnras/stac1721}
}

@article{R2Inoue2023,
author={Inoue, Akihiro and Ohsuga, Ken and Takahashi, Hiroyuki R. and Asahina, Yuta},
title={Modeling of Thermal Emission from {ULX} Pulsar {Swift J0243.6+6124} with General Relativistic Radiation {MHD} Simulations},
year={2023},
journal={ApJ},
volume={952},
pages={62},
doi={10.3847/1538-4357/acd6ea}
}

@article{R2Kayanikhoo2025,
author={Kayanikhoo, Fatemeh and Klu\'{z}niak, W{\l}odek and Abarca, David and {\v C}emelji\'{c}, Miljenko},
title={Energy Flow and Radiation Efficiency in Radiative {GRMHD} Simulations of Neutron Star Ultraluminous {X}-Ray Sources},
year={2025},
journal={ApJ},
volume={995},
pages={10}
}

@article{R2Metzger2008,
author={Metzger, B. D. and Piro, A. L. and Quataert, E.},
title={Time-dependent models of accretion discs formed from compact object mergers},
year={2008},
journal={MNRAS},
volume={390},
pages={781--797},
doi={10.1111/j.1365-2966.2008.13789.x}
}

\newpage

\begin{table*}
\centering
\caption{Parameters of the LEIA fit using the model averaged over each time bin. The fallback time is in the source frame, $P_0$ is the initial spin period, and $\eta_{\rm x}$ assumes $\beta_{\rm x}=1$, $\theta_j=10^\circ$ \citep{2025ApJ...994...17D}, and the input flux conversion and reference distance $d_{\rm ref}$ specified in Section~\ref{sec_3.2}. Errors are formal local $1\sigma$ covariance estimates, without systematic uncertainties. The fit gives $\chi^2=28.29$ for 18 degrees of freedom.}
\label{tab:fits}
\renewcommand{\arraystretch}{1.6}\addtolength{\tabcolsep}{2pt}
\resizebox{0.28\columnwidth}{!}{%
\begin{tabular}{l c }
\hline
\hline
Parameter & Value               \\ \hline \hline
$B\, (10^{15}\,{\rm G})$   & $0.65\pm0.28$   \\
$t_{\rm fb}\, ({\rm s})$ & $43.8\pm3.3$ \\
$P_0\, ({\rm ms})$       & $1.11\pm0.39$   \\
$\eta_{\rm x}\,(10^{-4})$        & $1.62\pm0.76$ \\

\hline

\end{tabular}%
}
\end{table*}

\begin{table*}
\centering
\caption{ Temporal scalings for Episodes I and II under the
assumptions and over the intervals specified in
Section~\ref{scaling}. Above the dashed line, $L_{\rm sd}$ is the adopted reference branch and the other rows are derived in this work. Below it are the measured decay indices of $E_{\rm pk}$, $E_{\rm br}$ and $F_{\rm GBM}$ from \citet{2025ApJ...994...17D}, with the two energies identified as $h\nu_m$ and $h\nu_c$, respectively. Entries denote proportionalities,
with $t$ measured from the trigger, $\tau=t-7\,{\rm s}$,
and $\mathcal K\simeq f_{\rm GBM}$.
Uncertainties in the powers of $\tau$ are propagated
from the observational decay indices, neglecting their
covariances; powers of $t$ follow the idealized engine
branches. Model systematics and uncertainty in the
evolution of $\mathcal K$ are not included.}\label{tab:evolution}
\renewcommand{\arraystretch}{1.6}\addtolength{\tabcolsep}{2pt}
\resizebox{0.6\columnwidth}{!}{%
\begin{tabular}{lcc}
\hline
Quantity & Episode I & Episode II \\
\hline
$L_{\rm sd}$
& $t^{2/7}$
& $t^0$ \\

$B'$
& $t^{-6/7}$
& $t^{-1}$ \\

$t'_{\rm eff}$
& $t^{9/7}\tau^{0.650\pm0.055}$
& $t^{3/2}\tau^{0.295\pm0.070}$ \\

$\epsilon_{\rm eff}$
& $\mathcal K_{\rm I}^{-1}t^{-2/7}\tau^{-0.71\pm0.07}$
& $\mathcal K_{\rm II}^{-1}\tau^{-2.81\pm0.24}$ \\

$\zeta$
& $\mathcal K_{\rm I}^{-1}t^{-5/7}\tau^{-0.555\pm0.078}$
& $\mathcal K_{\rm II}^{-1}t^{-1/2}\tau^{-2.215\pm0.253}$ \\

$\dot N'_e$
& $\mathcal K_{\rm I}^{-1}t^{-3/7}\tau^{-0.555\pm0.078}$
& $\mathcal K_{\rm II}^{-1}t^{-1/2}\tau^{-2.215\pm0.253}$ \\

$N_e$
& $\mathcal K_{\rm I}^{-1}t^{6/7}\tau^{0.095\pm0.096}$
& $\mathcal K_{\rm II}^{-1}t\,\tau^{-1.920\pm0.262}$ \\

$\gamma_m$
& $t^{3/7}\tau^{-0.155\pm0.035}$
& $t^{1/2}\tau^{-0.595\pm0.080}$ \\

$\gamma_c$
& $t^{3/7}\tau^{-0.650\pm0.055}$
& $t^{1/2}\tau^{-0.295\pm0.070}$ \\

$F_{\max}$
& $\mathcal K_{\rm I}^{-1}\tau^{0.095\pm0.096}$
& $\mathcal K_{\rm II}^{-1}\tau^{-1.920\pm0.262}$ \\
\hdashline
$\nu_m$
& $\tau^{-0.31\pm0.07}$
& $\tau^{-1.19\pm0.16}$ \\

$\nu_c$
& $\tau^{-1.30\pm0.11}$
& $\tau^{-0.59\pm0.14}$ \\

$F_{\rm GBM}$
& $\tau^{-0.71\pm0.07}$
& $\tau^{-2.81\pm0.24}$ \\

\hline
\end{tabular}
}
\end{table*}

\end{document}